\documentclass[longauth]{aa} 

\usepackage{graphicx}
\usepackage{txfonts}
\usepackage{subcaption}         
\usepackage{lscape}
\usepackage[colorlinks,linkcolor=blue,urlcolor=blue,citecolor=blue]{hyperref} 
\usepackage{hyperref}
\usepackage{microtype}
\usepackage{placeins}           
\usepackage{caption}                                
                                
\begin{document}
\nolinenumbers
\renewcommand{\thelinenumber}{}  
\renewcommand{\linenumbers}[1][]{}
\title{Decomposition of COWLS strong gravitational lenses into lens, source, and field light with a U-Net}


%
%
%

\author{Fatemeh Abedini\inst{\ref{Aalto},\ref{IASBS},\ref{Helsinki}}\thanks{e-mail: fatemeh.abedini@iasbs.ac.ir}
    \and Ghassem Gozaliasl\inst{\ref{Aalto},\ref{Helsinki}}\thanks{e-mail: ghassem.gozaliasl@aalto.fi}
    \and Xiaosheng Huang\inst{\ref{Sanfran}}
    \and Maarit Korpi-Lagg\inst{\ref{Aalto}}
    \and Alexis Finoguenov\inst{\ref{Helsinki}}
    \and Akram Hasani Zonoozi\inst{\ref{IASBS},\ref{HISKP}}
    \and Hollis~B.~Akins\inst{\ref{UAT}}
    \and Mohammed Benhayoun\inst{\ref{Helsinki}}
    \and Caitlin M.~Casey\inst{\ref{UAT},\ref{ucsb},\ref{DAWN}}
    \and Nicole E. Drakos\inst{\ref{HawaiiHilo}}
    \and Andreas L. Faisst\inst{\ref{Pasadena}}
    \and Carter Flayhart\inst{\ref{Rochester}}
    \and Maximilien~Franco\inst{\ref{UAT},\ref{CEA}}
    \and Hosein Haghi\inst{\ref{IASBS},\ref{HISKP}}
    \and Santosh~Harish\inst{\ref{Rochester}}
    \and Hossein Hatamnia\inst{\ref{Riverside}}
    \and Olivier~Ilbert\inst{\ref{LAM}}
    \and Atousa Kalantari\inst{\ref{IASBS}}
    \and Jeyhan~S.~Kartaltepe\inst{\ref{Rochester}}
    \and Ali Ahmad Khostovan\inst{\ref{Rochester},\ref{Kentucky}}
    \and Gavin Leroy\inst{\ref{Durham}}
    \and Daizhong Liu\inst{\ref{PurpleMObs}}
    \and Guillaume Mahler\inst{\ref{STAR}}
    \and Henry~Joy~McCracken\inst{\ref{IAP}}
    \and Jed McKinney\inst{\ref{UAT}}
    \and Nicolas McMahon\inst{\ref{Rochester}}
    \and Sahel Mesforoosh\inst{\ref{Aalto}}
    \and Louise Paquereau\inst{\ref{IAP}}
    \and Jason~D.~Rhodes\inst{\ref{JPL}}
    \and Brant E. Robertson\inst{\ref{Santacruz}}
    \and Ali Rostami-Shirazi\inst{\ref{IPM}}
    \and Rasha M. Samir\inst{\ref{NRIAG}}
    \and Stefan Schuldt\inst{\ref{Finca},\ref{Helsinki},\ref{Milano}}
    \and Diana Scognamiglio\inst{\ref{Duke}}
    \and Marko Shuntov\inst{\ref{DAWN},\ref{NBI},\ref{UG}}
    \and Bryce Wedig\inst{\ref{Washington}}
    \and Dale M. Weigt\inst{\ref{Aalto}}
    \and Zeyu Yang\inst{\ref{Aalto}}
}

\institute{
    Department of Computer Science, Aalto University, PO Box 15400, 00076, Espoo, Finland \label{Aalto}
    \and Department of Physics, Institute for Advanced Studies in Basic Sciences (IASBS), 444 Prof. Sobouti Blvd., Zanjan 45137-66731, Iran \label{IASBS}
    \and Department of Physics, P.O. Box 64, 00014 University of Helsinki, Finland \label{Helsinki}
    \and Department of Physics and Astronomy, University of San Francisco, San Francisco, CA 94117-1080, USA \label{Sanfran}
    \and Helmholtz-Institut für Strahlen-und Kernphysik (HISKP), Universität Bonn, Nussallee 14-16, D-53115 Bonn, Germany \label{HISKP}
    \and The University of Texas at Austin, 2515 Speedway Blvd Stop C1400, Austin, TX 78712, USA \label{UAT}
    \and Department of Physics, University of California, Santa Barbara, Santa Barbara, CA 93106 USA \label{ucsb}
    \and Cosmic Dawn Center (DAWN), Denmark \label{DAWN}
    \and Department of Physics, University of Hawaii, Hilo, 200 W Kawili St, Hilo, HI 96720, USA \label{HawaiiHilo}
    \and Caltech/IPAC, MS 314-6, 1200 E. California Blvd. Pasadena, CA 91125, USA \label{Pasadena}
    \and Laboratory for Multiwavelength Astrophysics, School of Physics and Astronomy, Rochester Institute of Technology, 84 Lomb Memorial Drive, Rochester, NY 14623, USA \label{Rochester}
    \and Université Paris-Saclay, Université Paris Cité, CEA, CNRS, AIM, 91191 Gif-sur-Yvette, France \label{CEA}
    \and Department of Physics and Astronomy, University of California, Riverside, 900 University Avenue, Riverside, CA 92521, USA \label{Riverside}
    \and Aix Marseille Univ, CNRS, LAM, Laboratoire d'Astrophysique de Marseille, Marseille, France \label{LAM}
    \and Department of Physics and Astronomy, University of Kentucky, 505 Rose Street, Lexington, KY 40506, USA \label{Kentucky}
    \and Institute for Computational Cosmology, Department of Physics, Durham University, South Road, Durham DH1 3LE, United Kingdom \label{Durham}
    \and Purple Mountain Observatory, Chinese Academy of Sciences, 10 Yuanhua Road, Nanjing 210023, China \label{PurpleMObs}
    \and STAR Institute, Quartier Agora - Allée du six Août, 19c B-4000 Liège, Belgium \label{STAR}
    \and Institut d'Astrophysique de Paris, UMR 7095, CNRS, and Sorbonne Université, 98 bis boulevard Arago, 75014 Paris, France \label{IAP}
    \and Jet Propulsion Laboratory, California Institute of Technology, 4800 Oak Grove Drive, Pasadena, CA 91001, USA \label{JPL}
    \and Department of Astronomy and Astrophysics, University of California, Santa Cruz, 1156 High Street, Santa Cruz, CA 95064, USA \label{Santacruz}
    \and School of Astronomy, Institute for Research in Fundamental Sciences (IPM), P. O. Box 19395-5531, Tehran, Iran \label{IPM}
    \and National Research Institute of Astronomy and Geophysics (NRIAG), Cairo, Egypt \label{NRIAG}
    \and Finnish Centre for Astronomy with ESO (FINCA), Quantum, Vesilinnantie 5, University of Turku, 20014 Turku, Finland \label{Finca}
    \and INAF-IASF Milano, Via Alfonso Corti 12, 20133 Milano, Italy \label{Milano}
    \and Department of Physics, Duke University, Durham, NC 27708, USA \label{Duke}
    \and Niels Bohr Institute, University of Copenhagen, Jagtvej 128, 2200 Copenhagen, Denmark \label{NBI}
    \and University of Geneva, 24 rue du Général-Dufour, 1211 Genève 4, Switzerland \label{UG}
    \and Department of Physics, Washington University, St. Louis, MO 63130, USA \label{Washington}
}

   \date{Received December 28, 2026}

\abstract{

Deep multi-band \textit{James Webb Space Telescope} (JWST) imaging of the COSMOS field reveals many strong gravitational lenses whose analysis requires separating the foreground lens, lensed source, and nearby field galaxies. We present a U-Net that decomposes four-band JWST/NIRCam images of strong lenses into lens, source, and field components while jointly predicting five parameters with uncertainties: the Einstein radius, lens-light axis ratio, source position ($x, y$), and source axis ratio (for single-source systems). Trained on $\sim 16,000$ PRISM simulations and adapted with COSMOS-Web backgrounds and unlabelled low-grade candidates, the network achieves $\sigma_{\rm NMAD}=0.038\arcsec$ for the Einstein radius and $\sigma_{\rm NMAD}=0.097$ for the lens-light axis ratio of single lenses, and recovers the F444W fluxes with median biases of $-2.7\%$ (lens) and $-1.5\%$ (source) on the simulated test set. Applied to $79$ COSMOS-Web Lens Survey (COWLS) candidates that were not used in training, the predicted components reproduce the observed images with residuals slightly above the noise level, mainly due to bright cores and artefacts. Relative to the COWLS catalogue, Einstein radii agree with $\sigma_{\rm NMAD}=0.199\arcsec$, bias $-0.002\arcsec$, and $r=0.66$; $75\%$ within $0.32\arcsec$ ($r=0.87$ for $17$ M25 lenses), and lens-light axis ratios agree closely ($\sigma_{\rm NMAD}=0.097$, bias $-0.021$, $r=0.82$), whereas F444W source fluxes show larger scatter than lens fluxes and are biased high. The remaining outliers in Einstein radius are mostly associated with group-scale or spiral lenses, close neighbours, or faint sources. At $8.5$\,ms per system on a GPU, the method offers a fast front end for JWST, Euclid, and Roman lens samples.
}

   \maketitle

\section{Introduction}
Strong gravitational lensing occurs when a massive foreground object, such as a galaxy or galaxy cluster, deflects and magnifies the light of a background source, as predicted by general relativity \citep{Einstein1936, Schneider1992, Narayan1996}, producing arcs, Einstein rings, or multiple images on the scale of the Einstein radius \citep[e.g.,][]{walsh1979,gavazzi2014,Kormann1994,Tessore2015}. Strong lenses provide valuable information about the Universe \citep{Koopmans2009,Treu2010,Sonnenfeld2021,Vegetti2024}: the magnification allows us to study faint high-redshift galaxies \citep[e.g.,][]{Coe2013,Vanzella2017,Vanzella2023,welch2022,Stiavelli2023,Adamo2024}, the image configuration measures the projected mass within the Einstein radius and the distribution of baryonic and dark matter (DM) \citep[e.g.,][]{Shu2018,Shajib2021,Wang2022}, and time delays between multiple images of variable sources measure the Hubble constant \citep[e.g.,][]{Refsdal1964,Treu2016,Shajib2022}.

The observed morphology depends on the geometry and properties of the lens and the source \citep{Sonnenfeld2023}: extended sources form arcs or, for close alignment, complete Einstein rings \citep{Vegetti2010,Vegetti2012,vanDokkum2024}, and quadruply imaged variable sources, such as quasars or supernovae, are particularly useful for time-delay cosmography \citep{Keeton1997,Oguri2010,millon2020}. Rarer configurations, such as double Einstein rings, are expected in large numbers from wide-area surveys \citep{Collett2015,wilde2022}, and the first double-source-plane candidates have been found with Euclid \citep{Li2026}.


Strong lenses are rare: only about one in several thousand galaxies is a detectable lens \citep{Walmsley2026, Xu2026}. Alongside deep searches with the \textit{James Webb Space Telescope} (JWST), such as COSMOS-Web \citep{Nightingale2025, Mahler2025} and the JWST Advanced Deep Extragalactic Survey (JADES; Wedig et al., in prep.), wide-area surveys such as \textit{Euclid} and LSST are expected to discover up to $10^{5}$ strong lenses \citep{Abell2009,Collett2015,Aussel2026,Xu2026}, and the \textit{Euclid} Data Release 1 already contains 15,072 high-confidence candidates \citep{Lines2026}. \textit{Roman} is expected to find a similar number in its High Latitude Wide Area Survey, with $0.11''$ pixels and a depth of about 26.5 AB mag \citep{Wedig2025,ROTAC2025}. Such large samples make automated methods essential \citep{More2016,Petrillo2017,Jacobs2017,Schaefer2018}.

Machine-learning methods for strong lensing are developed on realistic simulations, which can include effects such as line-of-sight (LoS) structures \citep{Host2012,Raney2020,roche2026}. These are built from hydrodynamical and cosmological simulations, such as IllustrisTNG \citep{nelson2019}, the Millennium Simulation, and MillenniumTNG \citep{Springel2005,Pakmor2023}, and from lensing codes such as \texttt{lenstronomy} \citep{Birrer2018,Birrer2021}, \texttt{pyHalo} \citep{gilman2020}, \texttt{SLSim} \citep{Khadka2026}, and \texttt{GLEE} \citep{suyu2010a,Suyu2012}.

Because few confirmed lenses have well-constrained physical properties, supervised machine-learning (ML) methods are usually trained on simulated images. Convolutional neural networks (CNNs), which apply a series of learned filters to detect features from edges to arcs and rings, are the most widely used ML method for images. They have been applied successfully to separate lenses from non-lenses \citep[e.g.,][]{Petrillo2017,Lanusse2018,Schaefer2018,Metcalf2019} and to estimate lens parameters such as the Einstein radius and axis ratio \citep[e.g.,][]{Hezaveh2017,Schuldt2021,Gawade2025,Busillo2026}.

Beyond identifying strong-lensing candidates and estimating their properties, analysing their images requires separating the foreground lens galaxy from the lensed source, which is one of the most challenging aspects of strong-lensing analysis \citep{Knabel2023,cao2025}, because the lens is typically brighter and can hide the arcs and rings. Inaccurate lens-light subtraction can introduce systematic errors in the photometry of the source and in the subsequent mass modelling, and may lead to the misinterpretation of source features such as dark-matter substructure or additional images \citep[e.g.,][]{peng2010,Gavazzi2012,joseph2014,Etherington2022}. If the light of the lens and the source is not separated, the source light can also bias the photometric redshifts and the stellar-population properties of the lens galaxy derived from spectral energy distribution (SED) fitting \citep{Nersesian2026}.


Furthermore, lens galaxies often exhibit complex structures, including boxy or discy shapes and twisting isophotes, which standard Sérsic profiles may fail to capture \citep[e.g.,][]{Hao2006,Kormendy2009,sersic1963,Nightingale2024}. More flexible approaches, such as Multi-Gaussian Expansion (MGE) and B-splines, can better describe these complex light profiles \citep[e.g.,][]{Cappellari2002,Cappellari2008,Bolton2006,Bolton2012,He2024}. Previous lens modelling work has relied on manual intervention by an expert to identify image positions and field galaxies \citep[e.g.,][]{Etherington2022,Tan2024,Nightingale2025}. Automated image-based methods therefore offer a promising approach to decomposing these components, particularly given the large number of systems expected from current and upcoming surveys. Such methods are already being incorporated into production modelling pipelines. For example, the Euclid Data Release 1 lens-modelling pipeline \citep{Nightingale2026} uses AstroVink-TREX \citep{Vincken2026}, a hybrid vision-transformer and convolutional architecture, to predict component maps and masks for the lens, lensed source, and nearby contaminants before mass modelling.

Pixel-level image segmentation provides a way to separate different components of strong-lensing systems by assigning a label to each pixel. This makes it possible to identify the spatial distributions of the lens galaxy, lensed source, and other objects in the field. The U-Net \citep{Ronneberger2015} is a CNN designed for this task. It first reduces the image step by step to extract its main features (the encoder), and then enlarges it back to the original size (the decoder), so that a label can be predicted for every pixel. U-Nets have been widely used for image segmentation in astronomy. For example, \citet{Ostdiek2022} trained an 11-class U-Net on simulated images to label each pixel as main lens, background, or one of nine subhalo mass bins, and labelled $98.7\%$ of the main-lens pixels correctly for smooth lenses. \citet{Bharath2024} combined a U-Net segmentation network with the DenseLens classifier, which reduced false positives by about $25\%$ and yielded 14 new lens candidates in KiDS DR4.

\citet{Tsang2024} trained a U-Net on more realistic mocks with real COSMOS galaxies as sources to detect dark-matter subhaloes, finding $71\%$ of systems with $10^{9}$--$10^{9.5}\,M_\odot$ subhaloes at a $10\%$ false-positive rate. \citet{Zhong2025} developed GGSL-UNet (where GGSL stands for galaxy--galaxy strong lensing), which separates multi-band images into lens, source, and noise components through pixel-wise probability masks. They applied it to 50 KiDS candidates and 17 \textit{HST} lenses from the BELLS GALLERY sample; their reconstructions give a lower $\chi^2$ than the published ray-tracing models, and the photometry of the recovered lens galaxies gives photometric redshifts consistent with the spectroscopic ones. \citet{Liu2026} used a U-Net to predict and subtract the lens light in observed KiDS DR4 images, after which a ResNet classifies the residuals; applied to $\sim$640\,000 galaxies, this yielded 88 grade-A lens candidates.

These studies show that U-Nets can be useful for strong lensing, but most have been tested only on simulations. Studies using real observations have mainly focused on a single task and used ground-based, \textit{HST}, or \textit{Euclid} images. Although three-component decomposition is now also used as a preprocessing step for downstream modelling pipelines, few approaches combine multi-band decomposition with joint estimation of lensing parameters and their uncertainties in a single pass. They have also rarely addressed the domain gap between simulations and deep \textit{JWST} observations or compared their predictions directly against independent lens models of real systems.

In this paper, we develop a U-Net to analyse strong lenses in JWST images. Using four NIRCam bands (F115W, F150W, F277W, and F444W) from COSMOS-Web \citep{Casey2023overview,casey2024,shuntov2025}, the network separates the lens, lensed source, and nearby galaxies, and estimates the main lensing parameters and their uncertainties. We train the network on simulated lenses produced with the PRISM pipeline (Gozaliasl et al., in sub.) and test it on 79 lenses from the COSMOS-Web Lens Survey \citep[COWLS;][]{Nightingale2025,Mahler2025,hogg2025} that were not used in training, and compare the predicted Einstein radii with those of published lens models. The network processes each system in 8.5\,ms on a single GPU, which makes it suitable as a first step towards measuring lens and source properties or selecting systems for detailed modelling in the large samples expected from JWST \citep{Gardner2006}, \textit{Euclid} \citep{laureijs2011,Lines2026}, LSST \citep{Abell2009,Ivezi2019}, and \textit{Roman} \citep{spergel2015,Wedig2025}.

The paper is organised as follows. Section~\ref{sec:Data} describes the PRISM simulations and the COWLS observations. Section~\ref{sec:method} presents the input preparation, the U-Net architecture, and the training, including the adaptation to observational data. Section~\ref{sec:Results} presents the results for the simulated and observed test sets and compares them with previous studies. Section~\ref{sec:Conclusion} summarises our conclusions and discusses limitations and future work. Additional details on the simulations, the method, the limitations on observed lenses, and the decompositions of all COWLS lenses are given in Appendices~\ref{app:sim}--\ref{app:cowls_all}.

Throughout this paper, magnitudes are given in the AB system \citep{oke1974}. We adopt a flat $\Lambda$CDM cosmology with $H_0 = 70\,\mathrm{km\,s^{-1}\,Mpc^{-1}}$, $\Omega_m = 0.3$, and $\Omega_\Lambda = 0.7$.

\section{Data}
\label{sec:Data}

\subsection{PRISM simulations}
\label{subsec:prism}
The Physically Realistic Image and Spectrum Modelling (PRISM) framework (Gozaliasl, in sub.) is a forward-modelling simulation pipeline designed to generate realistic strong gravitational lensing datasets spanning a wide range of galaxy morphologies. PRISM creates mock galaxies based on deep observational imaging, primarily from the JWST COSMOS-Web survey \citep{Casey2023overview}. The light distributions of lens and source galaxies are modelled using role-dependent Sérsic profiles, including multi-component structures (bulge, disc, and bar) across a ten-type morphological taxonomy. Alternatively, non-parametric light distributions can be generated by matching lens and source galaxies to subhalos in the IllustrisTNG cosmological hydrodynamical simulations (TNG100 and TNG50), using their stellar particles \citep{Pillepich2018,Springel2018,Nelson2018,nelson2019,Nelson2019TNG50}. Galaxy properties are assigned using empirically calibrated redshift, mass–size, and kinematic relations, and further constrained by the Fundamental Plane and Faber–Jackson relations \citep{vanderWel2014,Yang2025,Gozaliasl2025}. The models are calibrated against confirmed strong lenses from COWLS \citep{Nightingale2025,Mahler2025,hogg2025} and massive galaxies. PRISM also simulates multi-band photometry using SED templates based on stellar population synthesis and dust attenuation \citep{bruzual2003,Conroy2013,Calzetti2000}.

Lensing simulations in PRISM are performed using the {\fontfamily{cmtt}\selectfont lenstronomy} package \citep{Birrer2018,Birrer2021}. The framework supports mass models including singular isothermal ellipsoids (SIE; \citealt{Kormann1994}) and Navarro–Frenk–White (NFW) profiles \citep{Navarro1996}, with a redshift-dependent concentration–mass relation \citep{Duffy2008,Dutton2014}; dark-matter subhaloes are disabled in the default setup used here. The external shear is computed as the vector sum of a line-of-sight component ($\gamma_{\rm LOS} \in [0.005, 0.03]$) and singular isothermal sphere contributions from neighbouring field galaxies, capped at $|\gamma| = 0.15$ (with a median sample amplitude of $|\gamma| \approx 0.073$). The lens environment is drawn as isolated galaxies, pairs, or groups \citep{Toni2025,Gozaliasl2025}, and $95\%$ of default systems contain a single background source (with multi-source setups supported). For single lenses, the Einstein radius follows the intermediate-axis convention of \texttt{lenstronomy}, in which an elliptical lens encloses the same area within its critical curve as a circular lens with the same $\theta_{\rm E}$. For binary and group lenses, the Einstein radius is defined as the effective radius $\theta_{\rm E}=\sqrt{A_{\rm crit}/\pi}$, where $A_{\rm crit}$ is the area enclosed by the tangential critical curve of the combined mass distribution.


The simulated images incorporate NIRCam observational properties. The PSFs are empirical kernels derived from bright stars in the COSMOS-Web mosaics and vary spatially across the detector, with the local PSF evaluated on a position grid for the lens and surrounding field galaxies: the local PSF is applied to the lens and to each field galaxy according to its position. The images also include realistic sky backgrounds and detector effects such as inter-pixel capacitance (IPC), the brighter–fatter effect, detector non-linearity, and read noise \citep{Rauscher2015,Coulton2018,Plazas2018}. PRISM also generates non-lens systems that can resemble strong lenses, such as edge-on spiral galaxies, star-forming rings, merging galaxy pairs, and irregular clumpy galaxies, for training lens finders; these are not used in this work.

Many earlier training sets for lensing networks use analytic light profiles for the lens and the source, Gaussian noise, and no or randomly placed neighbouring galaxies \citep[e.g.,][]{Metcalf2019,Schaefer2018}, or real galaxy images from shallower or lower-resolution surveys \citep[e.g.,][]{Schuldt2021,cenameras2024}. PRISM instead links the lens and source properties through physical scaling relations, gives them consistent multi-band colours from stellar population models, places physically associated neighbours around the lens, and includes the PSFs and detector effects of NIRCam, so that the simulated images resemble the COSMOS-Web data in depth and colour.

\subsection{COWLS lenses}

The COWLS \citep{Nightingale2025,Mahler2025,hogg2025} is based on near-infrared imaging from COSMOS-Web, a JWST Cycle~1 Treasury programme of about 255\,h covering $0.54\,\mathrm{deg}^2$ in the COSMOS field \citep{Casey2023overview,casey2024,shuntov2025}. COSMOS-Web was observed with the Near Infrared Camera (NIRCam; \citealt{Rieke2023}) in four broad-band filters, F115W, F150W, F277W, and F444W, which trace the rest-frame optical to near-infrared light of typical lens galaxies. Mid-infrared imaging in F770W was also obtained over a smaller area with the Mid-Infrared Instrument (MIRI; \citealt{wright2022}). The NIRCam images reach $5\sigma$ point-source depths of about 26.6--28.2 AB mag, depending on the filter, with pixel scales of 30 and 60\,mas\,pixel$^{-1}$. This resolution and depth make it possible to identify small lensing features that are difficult to detect in previous wide-field surveys.

The methodology of the COWLS search is described in \citet{Nightingale2025}. Candidates were graded by visual inspection on a scale from S00 to S12, where higher scores indicate more confident lens classifications. The resulting catalogue contains more than 100 high-confidence strong lens candidates, in agreement with the approximately 107 detectable lenses predicted by \citet{hogg2025} with {\fontfamily{cmtt}\selectfont LensPop} and the JAGUAR mock galaxy catalogue \citep{Williams2018}. Among them are 17 high-quality candidates (M25) presented by \citet{Mahler2025}, selected for their large Einstein rings and arcs and distinct lens and source colours. COWLS covers a parameter space that has been difficult to explore with previous surveys, including lens galaxies at $z_\mathrm{lens}>2$, highly magnified sources at redshifts approaching the epoch of reionisation (e.g. a system with $z_\mathrm{lens}=2.02$ and $z_\mathrm{source}=5.10$; \citealt{shuntov2025}), and many small Einstein radii ($\theta_\mathrm{E}<1''$). Because all these systems were found in a single contiguous, deep, high-resolution field, COWLS provides a useful dataset for testing automated methods that separate blended lens and source light. The distributions of the main parameters of the simulated systems are shown in Appendix~\ref{app:sim}, together with those of the COWLS lenses where the catalogue provides the same quantity.

\section{Method}
\label{sec:method}

The goal of this work is to separate strong lensing systems into lens, source, and field components and predict the main lensing parameters using a U-Net. In this section, we first describe the input data and image preparation, then present the network architecture and training process, including its adaptation to observational data. Further details are given in Appendix~\ref{app:method}.

Figure~\ref{fig:flowchart} gives an overview of the method: the input data and their preparation (Sects.~\ref{subsec:input}--\ref{subsec:dataprep}), the U-Net (Sect.~\ref{subsec:unet}), and its training, including the adaptation to observational data (Sect.~\ref{subsec:training}).

\begin{figure*}[ht!]
    \includegraphics[width=1\textwidth]{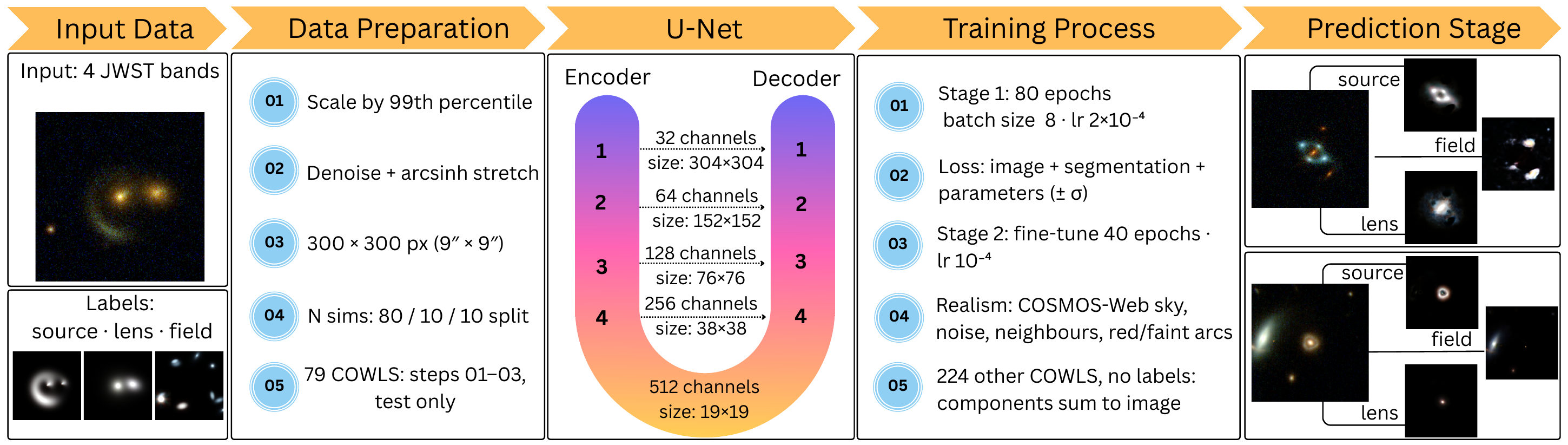}
    \caption{Overview of the method. Four-band NIRCam images are processed by a U-Net to predict the source, lens, and field components, segmentation map, and lens and source parameters with uncertainties. The network is trained on $15\,820$ PRISM simulations and adapted using COSMOS-Web backgrounds and unlabelled COWLS images. Right: example decompositions of a simulated system (top) and a COWLS lens (bottom). Colour images combine the four bands (Sect.~\ref{subsec:unet}).}
    \label{fig:flowchart}
\end{figure*}

\subsection{Input data}
\label{subsec:input}
The input data consist of simulated strong-lensing systems. For each system we have the combined image ($X$) and its three components: the lens galaxy ($L$), the lensed source ($S$), and the surrounding field ($F$), in the four NIRCam bands $b$ = F115W, F150W, F277W, and F444W. The component images are convolved with the same PSF as the combined image but contain no noise, so that $X = L + S + F + N$, where $N$ is the noise; the network therefore separates the observed light into its components and does not deconvolve them. We cut the central $300 \times 300$ pixels from the $400 \times 400$ pixel PRISM images, which gives cutouts of $9'' \times 9''$ at a pixel scale of $0.03''$. We chose this size to keep the native $0.03''$ pixel scale while containing the lensed images of most systems.

In the PRISM simulations, only the combined image contains noise. For the COWLS images, we resample F277W and F444W, which are available at $0.06''$, to the $0.03''$ grid by bilinear interpolation after converting the images to surface brightness, so that the total flux is conserved.

\subsection{Data preparation}
\label{subsec:dataprep}
All images are normalised before training. For each system, we define a linear normalisation scale, $s$, as the 99th percentile of the positive pixel values of the combined image across all four bands. The combined image and all three component images are divided by this scale, giving $X_{\rm norm}$, $L_{\rm norm}$, $S_{\rm norm}$, and $F_{\rm norm}$. Using a single scale for all components of a system preserves their relative fluxes and the flux relation between the combined image and its components. In the normalised images, negative pixel values, which come from the noise, are kept, and bright pixels can have values above one.

Because the lens is often much brighter than the lensed source, the network input is an \texttt{arcsinh}-stretched version of the combined image, which makes faint source features easier to detect; the target images are not transformed. For each system, we compute an input scale, $s_{\rm in}$, the 99th percentile of the positive pixel values of $X_{\rm norm}$ in the central $80\times80$ pixels ($2.4''\times2.4''$), which is dominated by the lens galaxy. We also measure the noise level in each band, $\sigma_b$, from the empty sky pixels of the image. We define the softening parameter as
\begin{equation}
    \beta_{\rm s} = \max\left(\frac{s_{\rm in}}{20},\,4\sigma\right),
\end{equation}
where $\sigma$ is the median of the four band-specific noise levels $\sigma_b$. Negative pixel values are set to zero, and pixels below $1.5\sigma_b$ in each band are also set to zero to suppress low-level noise. The network input for each band is then
\begin{equation}
Y_b = \mathrm{clip}\left[
\frac{\sinh^{-1}(X_{{\rm norm},b}/\beta_{\rm s})}{\sinh^{-1}(2s_{\rm in}/\beta_{\rm s})}, 0, 1 \right],
\end{equation}
so that the input values lie in the range $[0,1]$. These parameters were set empirically rather than by a formal optimisation.

The segmentation labels are derived from the true component images: a pixel is assigned to a component if the smoothed, four-band sum of that component exceeds three times its noise level. The labels are multi-label, so a pixel can belong to more than one component, for example where a lensed arc overlaps the lens or a field galaxy.

The simulation set contains $19\,813$ systems, a random selection of the PRISM systems with $\theta_{\rm E} \le 3''$: $13\,505$ single-galaxy, $5\,637$ binary, and $671$ group lenses. We divided it into training, validation, and test sets with approximately $80\%$ ($15\,820$), $10\%$ ($1\,975$), and $10\%$ ($2\,018$) of the systems, respectively. To ensure that the test data contain unseen lenses, we grouped the images by their base lens: all variations of the same base lens were assigned to the same subset and were not shared between the training, validation, and test sets. The test set is used only for the final evaluation; the model is selected on the validation set.

The COWLS images are prepared in the same way as the simulations, using the same functions. We retrieve the COWLS images, which are cutouts from the COSMOS-Web stage 3 mosaics, from their GitHub repository.\footnote{\url{https://github.com/Jammy2211/COWLS_COSMOS_Web_Lens_Survey}} As a test set, we use the $79$ lens candidates with grades M25 and S07--S12, i.e. the confirmed and high-quality candidates. Although the PRISM base lenses are built on parameters of COWLS candidates, these parameters, including the Einstein radius, are varied between the simulated realisations, so the training set does not reproduce individual COWLS lenses, and the images of the COWLS test lenses are never used in training. Details of the data preparation are given in Appendix~\ref{app:dataprep}.

\subsection{The U-Net}
\label{subsec:unet}
U-Net is a fully convolutional encoder--decoder architecture originally developed for biomedical image segmentation \citep{Ronneberger2015}. It consists of an encoder that extracts features at progressively lower spatial resolutions and a decoder that restores the spatial resolution, using skip connections to pass fine spatial detail from the encoder to the decoder.

Image segmentation, the assignment of each pixel to a class or object, is a well-studied problem in computer vision \citep[see the review by][]{Minaee2021}. Fully convolutional networks \citep{Long2015} first allowed pixel-wise predictions for images of any size; later architectures add context on several scales through pyramid pooling \citep{Zhao2017} or atrous convolutions \citep{Chen2018}, and recent models are based on transformers \citep{Kirillov2023}. Our network combines segmentation with a decomposition of the image: in addition to assigning pixels to the lens, source, and field, it predicts the flux of each component in every pixel.

The four bands are processed by separate encoder branches with shared weights, and an additional branch processes an RGB composite of the same system. Although it contains no additional information beyond that in the four individual bands, the composite presents the colour contrast between the typically red lens, the bluer lensed source, and field galaxies explicitly. Each encoder branch has four levels with 32, 64, 128, and 256 channels, and the features of the five branches are concatenated and combined at every level. The bottleneck uses atrous spatial pyramid pooling \citep{Chen2018} to capture structures on different scales, and the decoder combines its output with the fused encoder features through skip connections.

The decoder ends in two heads. The decomposition head predicts the lens, source, and field images, $\hat{L}_b$, $\hat{S}_b$, and $\hat{F}_b$, in each band $b$, with a softplus activation to ensure non-negative fluxes. The segmentation head predicts three probability maps, $P_L(p)$, $P_S(p)$, and $P_F(p)$, which give the probability that pixel $p$ belongs to the lens, source, or field. The segmentation is multi-label, so that a pixel can belong to several components, for example where a lensed arc lies on top of the lens.

In addition, the network estimates five physical parameters, each with an uncertainty: the Einstein radius $\theta_{\rm E}$, the lens light axis ratio $q_{\rm lens}$, the source position $(x_s,y_s)$ relative to the lens, and the source axis ratio $q_{\rm source}$. The orientations (position angles) of the lens and the source are not predicted, since we focused on the parameters most needed as starting values for lens modelling; the lens orientation can be measured directly from the predicted lens image. For each parameter, the network predicts a standardised value and a Laplace scale parameter, which gives its uncertainty \citep[cf.][]{Kendall2017}. The lens position is not predicted directly; it is measured as the flux-weighted centroid of the predicted lens image.

\subsection{Training}
\label{subsec:training}
The network is trained jointly for image decomposition, segmentation, and parameter estimation by minimising the total loss
\begin{equation}
    L_{\rm total} = L_{\rm decomp} + \lambda_{\rm seg}L_{\rm seg} + \lambda_{\rm par}L_{\rm par} + L_{\rm reg},
\end{equation}
where $L_{\rm decomp}$ measures the difference between the predicted and true component images, $L_{\rm seg}$ compares the segmentation with the labels, $L_{\rm par}$ measures the errors of the predicted physical parameters, and $L_{\rm reg}$ adds constraints that improve the physical consistency of the decomposition. The weights $\lambda_{\rm seg}=1$ and $\lambda_{\rm par}=0.1$ set the relative importance of the segmentation and parameter terms; $\lambda_{\rm par}$ was chosen so that the parameter and image terms have losses of similar size at the start of training, so that neither dominates. The decomposition loss is an L1 loss with higher weights for the source and for the regions where the lens and the source overlap, because the lensed source is much fainter than the lens and covers fewer pixels, so that with equal weights the loss would be dominated by the lens. The segmentation loss is a weighted binary cross-entropy, and the parameter loss is the Laplace negative log-likelihood, which optimises the parameter estimates and their uncertainties jointly. 
We train with the AdamW optimiser \citep{Loshchilov2017}, using a learning rate of $2\times10^{-4}$, a cosine learning-rate schedule, and a batch size of $8$. During training, each image is randomly flipped and shifted by up to six pixels, and systems with large Einstein radii, which are rare in the simulations, are drawn with a higher weight. After each epoch we evaluate the model on the validation set and keep the epoch with the lowest validation loss. The model is first trained for $80$ epochs on the simulations only. The full architecture is described in Appendix~\ref{app:unet}.

\subsubsection{Adaptation to observational data}
\label{subsec:optimizing}
Despite the realism of the simulations, differences between simulated and observed images remain, as also found for machine-learning lens searches in \textit{Euclid} data \citep{Xu2026,Lines2026}. The observed images contain real backgrounds with correlated noise, artefacts, and field galaxies that are often closer to the lens and more varied in shape and colour than in the simulations. Their noise level varies from lens to lens with the depth of the COSMOS-Web mosaic, and some lensed sources are redder and fainter than the simulated ones.

We therefore continue the training from the simulation model for $40$ further epochs with a learning rate of $10^{-4}$, adding the augmentations and the loss terms described below. All augmentations are applied only to the training images; the validation images receive the same types of changes with a fixed random seed, so that the selected model is optimised for realistic conditions. In all cases the labels remain exact, because every added structure is assigned to a known component.

First, to introduce real backgrounds, with a probability of $0.6$, the full simulated image is added to one of $1737$ stamps of $9''\times9''$ extracted from the COSMOS-Web DR1 NIRCam mosaics, scaled to the brightness of a randomly chosen COWLS lens. Only the detected sources of the stamp are added to the field target, so that the network is not trained to reproduce the sky noise. For images that are not placed on a real background, with a probability of $0.5$, we use the noise level of a randomly chosen low-grade COWLS image (grades S00--S06, which are not in the test set).

We also account for the presence of nearby galaxies, which often accompany real lenses. Without this augmentation, the network therefore assigned nearby galaxies to the lens, so we add simulated and real companion galaxies, labelled as field. In addition, because some observed arcs are redder and fainter than the simulated sources, the colour and brightness of the source are randomly changed.

Finally, we include unlabelled observed images during training (224 S00–S06 candidates). At each training step, a batch of four real images is processed in addition to the simulated batch, and we require that the predicted components reproduce the observed image. The simulations continue to determine how the light is divided between the components, while the observed images constrain the total amount and distribution of the light.

In addition, the overlap term of $L_{\rm decomp}$ is extended to the source-field and lens-field overlaps, so that the lensed arcs are not absorbed by superposed field galaxies, and the weight of the lens axis ratio in $L_{\rm par}$ is raised from 0.5 to 3.

The noise of the PRISM simulations and of the COSMOS-Web stamps is correlated between neighbouring pixels in a similar way, whereas our resampling of the COWLS F277W and F444W images to $0.03''$ increases this correlation. We tested the effect of this difference by applying the same resampling to simulated test systems; it has only a small effect on the results (Appendix~\ref{app:adaptation}).

The design of these augmentations was guided by the failure cases we found on COWLS lenses, for example nearby galaxies assigned to the lens, or faint red arcs assigned to the field. The COWLS test lenses are not used for training or for selecting the model, but since these failure cases were found on them, the COWLS results are not a fully blind test; the simulated test set, which was not inspected during development, provides the blind evaluation.

The simulation-only training took about $6$ hours and the adaptation about $5$ hours on one NVIDIA A100 GPU (80 GB). The selected models are those of epoch $75$ (of $80$) and epoch $40$ (of $40$), respectively, by the final epochs, the validation loss had plateaued in the first stage and was decreasing only slowly in the second.

\section{Results}
\label{sec:Results}

\subsection{Simulated test set}
\label{subsec:results_prism}
After training, we apply the U-Net to the 2018 simulated test systems (1379 single lenses, 569 binaries, and 70 groups), which were not used in
training or validation. All results in this section use the final (adapted) model.

\begin{figure*}[ht!]
    \centering
    \includegraphics[width=0.85\textwidth]{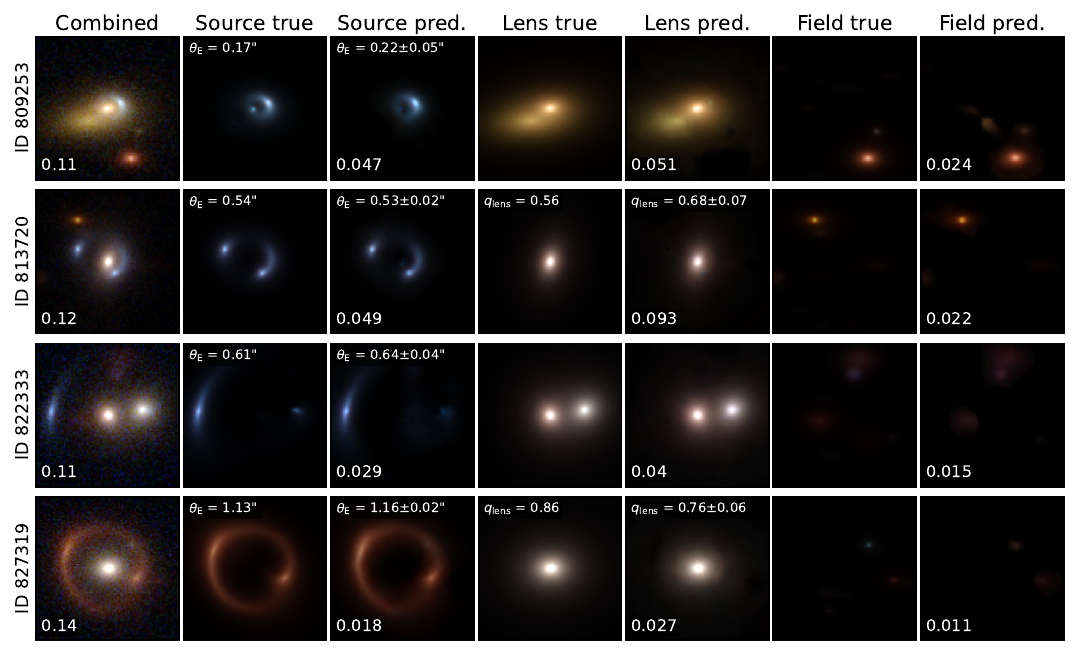}
    \caption{Decomposition of four simulated test systems by the U-Net, showing the input images and true and predicted source, lens, and field components as RGB composites. All panels use the same asinh stretch per band. Numbers indicate the per-pixel RMSE, while the source and lens panels show the true and predicted Einstein radii and lens-light axis ratios, respectively (prediction $\pm1\sigma$). True components are noise-free. Each panel shows the central $2(\theta_{\rm E}+1'')$ region.}
    \label{fig:sim_seg}
\end{figure*}

Figure~\ref{fig:sim_seg} shows four examples, with all images displayed in RGB. The network successfully recovers the shape and position of the source arcs, including the counter-images close to the lens. It also reproduces the lens light well, with small differences mainly where the arcs cross the lens. In these regions, $96\%$ of the source light and $99\%$ of the lens light are recovered. The field galaxies are also identified at the correct positions, although their predicted shapes are slightly larger and smoother than the true ones, probably because the network averages over the possible shapes where the faint outer parts of these galaxies are close to the noise level. The source is recovered similarly well in all four filters, while the lens is better recovered in the longer-wavelength filters, where its emission is stronger. When a source arc overlaps with a field galaxy, the network recovers $94\%$ of the source light, compared with $98\%$ in regions without overlapping objects. The remaining light is assigned to the field, making the source slightly fainter in regions close to bright neighbouring galaxies.

\begin{figure*}[ht!]
    \centering
    \includegraphics[width=0.8\textwidth]{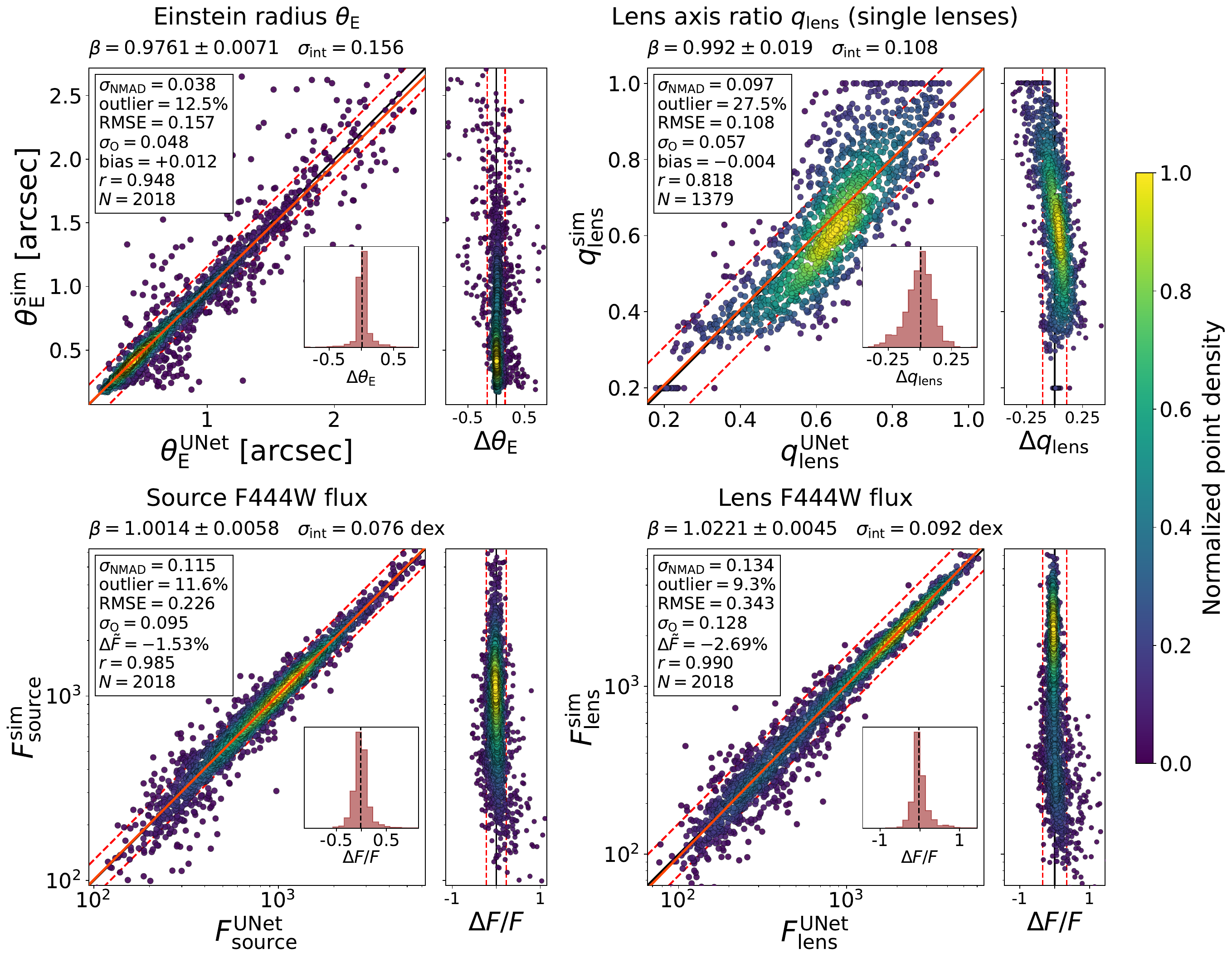}
    \caption{Predicted versus true values for the $2018$ simulated test systems: $\theta_{\rm E}$, $q_{\rm lens}$ (for $1379$ single lenses), and source and lens F444W fluxes. Colours indicate point density. The black solid line shows the one-to-one relation, and red dashed lines mark $\pm1\sigma$. The orange line shows the Bayesian linear fit. Side panels show prediction-minus-truth residuals, with their distributions in the insets. Flux statistics are based on relative differences ($\Delta F/F$), with the fits performed in $\log F$. See Sect.~\ref{subsec:results_prism} for the statistical definitions.}
    \label{fig:sim_params}
\end{figure*}

Figure~\ref{fig:sim_params} compares the predicted and true values of $\theta_{\rm E}$, $q_{\rm lens}$ (lens light axis ratio, for single lenses only), and the total F444W fluxes of the source and lens. For each parameter, we calculate the difference between the predicted and true values, $\Delta = \hat{y} - y$, for every test system and use six statistics to describe the results. The normalised median absolute deviation (NMAD), $\sigma_{\rm NMAD} = 1.48\,\mathrm{median}(|\Delta|)$, measures the typical error and is less sensitive to a small number of large errors. The outlier fraction is the fraction of systems with $|\Delta| > \sigma$, where $\sigma$ is the standard deviation of $\Delta$. The root-mean-square error, $\mathrm{RMSE} = \sqrt{\langle\Delta^2\rangle}$, measures the overall error, including large errors, while $\sigma_{\rm O}$ is the RMSE calculated using only systems that are not outliers. The bias is the mean of $\Delta$ and shows whether the predictions are systematically too high or too low. Finally, $r$ is the Pearson correlation coefficient between the predicted and true values. For the fluxes, the errors increase with flux, so we use the fractional difference, $\Delta F/F = (\hat{F}-F)/F$, instead of $\Delta$. We report the median fractional difference as the bias.

In Fig.~\ref{fig:sim_params} we also fit the relation between the true and predicted values with a Bayesian linear model \citep{Kelly2007},
\begin{equation}
y_{\rm sim} = \alpha + \beta\,(x_{\rm UNet} - x_0) + \epsilon,
\qquad \epsilon \sim \mathcal{N}(0, \sigma_{\rm int}^2),
\end{equation}
where $x_0$ is the median predicted value and $\sigma_{\rm int}$ is the standard deviation of the true values about the fitted relation. We do not include the predicted uncertainties in the fit, so $\sigma_{\rm int}$ includes the scatter due to prediction errors. For the fluxes, $x$ and $y$ are $\log_{10}$ fluxes and $\sigma_{\rm int}$ is in dex. A one-to-one relation corresponds to $\beta = 1$ and $\alpha = x_0$.

The Einstein radius is recovered very well over the full range from $0.15''$ to $3''$, with
$\sigma_{\rm NMAD}=0.038''$, a bias of $+0.012''$, and $r=0.948$. For galaxy-scale (single) lenses alone, $\sigma_{\rm NMAD} = 0.025''$. Most of the systems follow the
one-to-one relation closely: without the $12.5\%$ outliers the scatter is $\sigma_{\rm O}=0.048''$.
The larger RMSE ($0.157''$) comes from these outliers, mainly binaries and groups, whose Einstein
radius is harder to define from the image alone. The lens axis ratio of single lenses is also recovered well ($\sigma_{\rm NMAD}=0.097$, bias $=-0.004$, $r=0.818$, and $27.5\%$ outliers). The binned medians follow the one-to-one relation over the full range, while the linear fit yields a slope of $\beta=0.992$, is close to unity, indicating little scale-dependent bias. This is also reflected in the shape of the distribution around the one-to-one relation.

The F444W fluxes of the source and the lens are recovered with median fractional biases of
$-1.5\%$ and $-2.7\%$. In all four bands, the biases of the three components are within $4\%$.
The scatter (half the 16th--84th percentile range of $\Delta F/F$) is smallest for the source
($9$--$12\%$), larger for the lens ($15$--$22\%$, smallest in the long-wavelength bands), and
largest for the field ($20$--$24\%$), whose objects are often faint. Of the true lens, source, and field pixels, $87\%$, $94\%$, and $90\%$ are assigned to the correct component. The intersection over union (IoU), which also counts pixels wrongly assigned to a component, is $0.83$ and $0.85$ for the lens and the source. For the field it is lower ($0.16$), because the predicted field masks extend further into the faint outer parts of the galaxies than the true masks.


The source positions of single lenses are recovered with $\sigma_{\rm NMAD}=0.030''$ in $x$ and $0.029''$ in $y$, corresponding to about one pixel ($r=0.93$ and $0.97$, respectively). The lens positions are measured as the flux-weighted centroids (first brightness moments) of the predicted lens images and compared with the centroids of the true lens images measured in the same way. They have $\sigma_{\rm NMAD}=0.026''$ in both $x$ and $y$, with a median offset of $0.030''$ between the predicted and true lens centres. The distributions of positional offsets are centred close to zero for both the lens centres and source positions, indicating negligible systematic shifts (see Appendix~\ref{app:sim}).

The source axis ratio is the most difficult parameter to predict ($\sigma_{\rm NMAD}=0.155$, $r=0.76$). Overall, the predicted values are closer to the average than the true values. As a result, elongated sources are predicted to be too round, giving an overall bias of $+0.06$, while very round sources are predicted to be too elongated. For sources with $q_{\rm source}\geq0.8$, the predicted values are on average $0.10$ lower than the true values. This is expected because we only observe the lensed arcs, not the source directly. The arc shapes are mainly determined by the lens, while the PSF further blurs the source.

The predicted uncertainties are also close to the expected values. For the five parameters, $62$--$69\%$ of the true values fall within the predicted $1\sigma$ uncertainties, close to the $68\%$ expected for perfectly estimated uncertainties. Averaging predictions over the eight rotations and reflections of each image changes parameter scatter by less than $10\%$ and component fractional errors by $3\text{--}4\%$. The spread across orientations is also $3\text{--}7\times$ smaller than the predicted $1\sigma$ uncertainties (e.g., ${\sim}0.010^{\prime\prime}$ versus $0.038^{\prime\prime}$ for $\theta_{\rm E}$), showing the network is already nearly invariant to orientation.

\begin{figure}[ht!]
     \includegraphics[width=1\columnwidth]{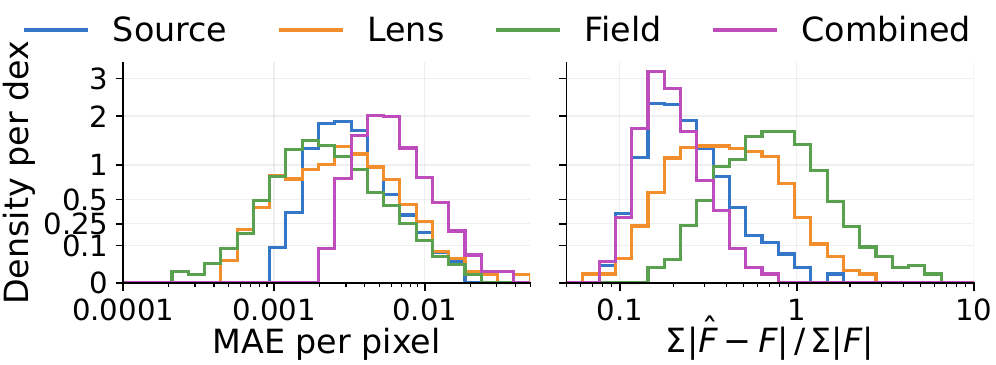}
    \caption{Distribution of pixel errors for the $2018$ simulated test systems, showing the predicted source, lens, and field components, and their sum compared with the true (noise-free) total. Left: mean absolute error (MAE) per pixel; right: fractional absolute error, $\sum|\hat{F}-F|\,/\,\sum|F|$. Both metrics are computed over all pixels and four bands. Histograms are unit-normalised, with logarithmic x-axes and square-root-scaled y-axes.}
    \label{fig:sim_histo}
\end{figure}

Figure~\ref{fig:sim_histo} shows the distribution of the pixel errors for each component. The mean
absolute error (MAE) per pixel is similar for the three components, with medians of $0.0029$, $0.0028$, and
$0.0021$ (normalised units) for the source, the lens, and the field, respectively. Relative to their own light, however,
they differ clearly: the median fractional error is smallest for the source ($0.21$), larger for the lens
($0.38$), and largest for the field ($0.72$). The source light is concentrated in bright arcs, whereas the
lens light extends over a large area with faint outer parts, where small pixel errors add up. The field has
the broadest distribution: in many systems the field contains only faint objects, so its total flux is small
and the fractional error becomes large. The sum of the three predicted components reproduces the sum of the
true components with a median fractional error of $0.18$. Table~\ref{tab:thetaE_groups} summarises the $\theta_{\rm E}$ accuracy across lens types and Einstein-radius ranges, where scatter rises and $\theta_{\rm E}$ is underestimated above $1.5^{\prime\prime}$. The recovery of other parameters also becomes less accurate for more complex lens systems. The lens axis ratio is still reasonably well recovered, with $\sigma_{\rm NMAD}=0.097$, $0.132$, and $0.154$ for galaxy-scale, binary, and group-scale lenses, respectively. However, the source axis ratio and position show larger scatter, especially for group-scale lenses. For example, the scatter in the recovered source positions increases from about $0.03''$ for galaxy-scale lenses to $0.72''$ and $0.88''$ for group-scale lenses in the two coordinates.

\begin{table}[t]
\centering
\caption{Simulated test-set $\theta_{\mathrm{E}}$ accuracy by subset.}
\label{tab:thetaE_groups}
\small
\begin{tabular}{lcc}
\hline\hline
Subset & $\sigma_{\mathrm{NMAD}}$ [$^{\prime\prime}$] & Outliers \\
\hline
Galaxy-scale & 0.025 & 2\% \\
Binary & 0.127 & 31\% \\
Group-scale & 0.330 & 64\% \\
$\theta_{\mathrm{E}} < 1.0^{\prime\prime}$ & 0.030 & -- \\
$1^{\prime\prime}\text{--}1.5^{\prime\prime}$ & 0.068 & -- \\
$1.5^{\prime\prime}\text{--}2.0^{\prime\prime}$ & 0.11 & -- \\
$> 2.0^{\prime\prime}$ & 0.36 & -- \\
\hline\hline
\end{tabular}
\end{table}

\subsection{Application to COWLS lenses}
\label{subsec:results_cowls}
We apply the final U-Net to the $79$ COWLS lens candidates with grades M25 and S07--S12, none of which were used in training. Figure~\ref{fig:cowls_seg} shows four confirmed (M25) lenses in F444W; the other lenses are shown in Appendix~\ref{app:cowls_all}. We show this band because the lensed sources, which are mostly at high redshift and often dusty, are generally best detected at the longest wavelengths. The results for all $79$ lenses in all four bands and in RGB are available on Zenodo\footnote{\href{https://doi.org/10.5281/zenodo.24085965}{doi:10.5281/zenodo.24085965}}. For comparison, the third column shows the COWLS lens-subtracted image, that is, the observed image minus the lens-light model of \citet{Nightingale2025}, which is independent of our method.

The predicted source component reproduces the positions and shapes of the observed arcs and multiple images in the COWLS lens-subtracted images, including the complete Einstein ring of COSJ100024+015334. To measure this, we compare the U-Net prediction with the COWLS lens-subtracted image in F444W within $\theta_{\rm E}+1''$ of the centre, where the lensed light lies. Because the lens-subtracted image contains all light except that of the lens, we compare it with the sum of the predicted source and field images. This comparison therefore tests how well the network removes the lens light, but not how well it separates the source from the field galaxies, which cannot be tested independently on the observed lenses. Of the pixels detected above $3\sigma$ in the COWLS image, a median of $77\%$ are also detected in the prediction, and the pixel values have a median correlation of $r = 0.63$ ($0.73$ for the M25 lenses). The agreement is similar in F277W and F150W and lower in F115W, where the sources are fainter. The prediction contains a median of $1.4$ times the flux of the COWLS lens-subtracted image, because the U-Net assigns part of the bright lens core to the source; in COSJ100024+015334, for example, this light appears as a spot at the centre of the predicted source, which is not present in the COWLS image. The predicted lens is smooth and centred, and nearby galaxies are assigned to the field, not to the lens. Over all $79$ lenses, the centre of the predicted lens lies a median of $0.075''$ (2.5 pixels) from the image centre; $10$ lenses are offset by more than $0.3''$, mostly systems with two lens galaxies or a bright neighbour close to the lens. This excess and its consequences for the source photometry are discussed in Appendix~\ref{app:limitations}.

To check how well the three predicted components describe the observed image, we compute the residual
image: we subtract the predicted lens, source, and field from the observed image and divide by the noise
level $\sigma$. If the decomposition is complete, the residual image contains only noise, with a scatter of
one. This is the case for most pixels: the robust scatter of the residuals is $0.80$--$1.08$ for the four
lenses in Fig.~\ref{fig:cowls_seg}, and has a median of $1.03$--$1.07$ in the four bands for all $79$ lenses
($16$th--$84$th percentiles $0.99$--$1.17$). The remaining residuals are concentrated near the centre of the
lens, where it is brightest and small differences in its light profile are largest compared with the noise:
pixels with $|{\rm residual}|>5\sigma$ make up only $1.5$--$3.4\%$ of the F444W image for the four lenses in
Fig.~\ref{fig:cowls_seg} (and less than $1\%$ in F115W and F150W), and more than half of them lie within $1''$
of the centre. Within $3''$ of the centre, the three predicted components together contain a median of
$101$--$104\%$ of the observed flux in the four bands, i.e.\ on average the observed light is fully
accounted for; for individual lenses this ratio scatters between $91\%$ and $131\%$ ($16$th--$84$th
percentiles), because faint predicted light can extend over pixels where the observed background is slightly
negative. The network therefore distributes almost all of the observed light among the three components,
even for real images, whose backgrounds, neighbours, and noise properties differ from the simulations.

\begin{figure*}[ht!]
    \centering
    \includegraphics[width=0.8\textwidth]{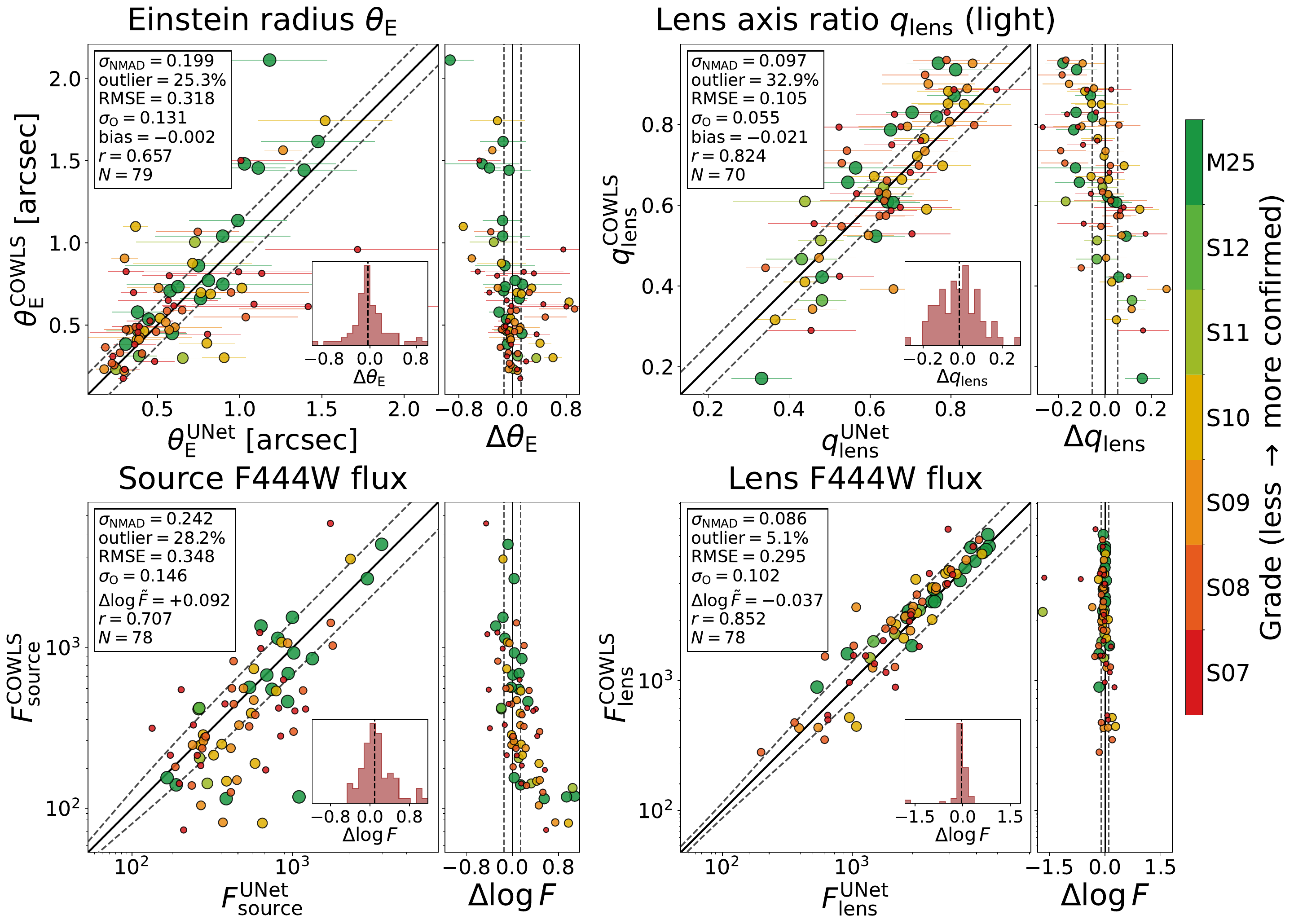}
    \caption{Comparison of the U-Net predictions with catalogue measurements for the $79$ COWLS lenses: Einstein radius, lens-light axis ratio, source F444W flux, and lens F444W flux. Colours and symbol sizes indicate the lens grade. Horizontal error bars show the predicted $1\sigma$ uncertainties. The solid lines indicate the one-to-one relations, and the dashed lines in the Einstein radius panel show $\pm1\sigma$, where $\sigma$ is the standard deviation of the differences; systems outside these lines are counted as outliers. The flux residuals are shown in logarithmic units (dex). Statistics are defined in Section~\ref{subsec:results_prism}.}
    \label{fig:cowls_radius}
\end{figure*}

Figure~\ref{fig:cowls_radius} compares the U-Net predictions with the measurements in the COWLS catalogue of \citet{Nightingale2025} for four parameters. For the Einstein radius, we find $\sigma_{\rm NMAD}=0.199''$, a bias of $-0.002''$, and $r=0.66$ for all $79$ lenses. The median ratio of predicted to catalogue Einstein radius is $0.92$, with $43\%$ of the lenses agreeing within $20\%$ and $25\%$ differing by more than a factor of $1.5$. For the $17$ confirmed (M25) lenses, the correlation is stronger ($r=0.87$), with $59\%$ agreeing within $20\%$ and only two ($12\%$) differing by more than a factor of $1.5$. Their Einstein radii are, however, underestimated on average (median ratio $0.86$, bias $-0.15''$), consistent with the larger Einstein radii of the confirmed lenses. The systematic underestimation of large Einstein radii cannot be explained by differences in the definitions adopted by PRISM (\texttt{lenstronomy}) and the COWLS catalogue (PyAutoLens), since both define the Einstein radius from the area enclosed by the critical curve. Any residual difference between these definitions is expected to be small (at most a few per cent for typical axis ratios). Moreover, the same underestimation is observed in the simulated test set, where the predicted and true Einstein radii are measured using exactly the same definition. This indicates that the effect is related to the network predictions rather than to differences in the Einstein-radius conventions.

The lens-light axis ratios are also recovered reasonably well, with $\sigma_{\rm NMAD}=0.097$, bias $-0.021$, and $r=0.82$ for the $70$ lenses with available catalogue measurements. For the F444W fluxes, the source fluxes show larger scatter ($\sigma_{\rm NMAD}=0.242$), with a median residual of $0.092$ dex and $r=0.71$. The lens fluxes are more tightly recovered, with $\sigma_{\rm NMAD}=0.086$, a median residual of $-0.037$ dex, and $r=0.85$. These results indicate better agreement for the lens-light axis ratio and lens flux than for the source flux.

\begin{figure*}[ht!]
    \centering
    \includegraphics[width=0.85\textwidth]{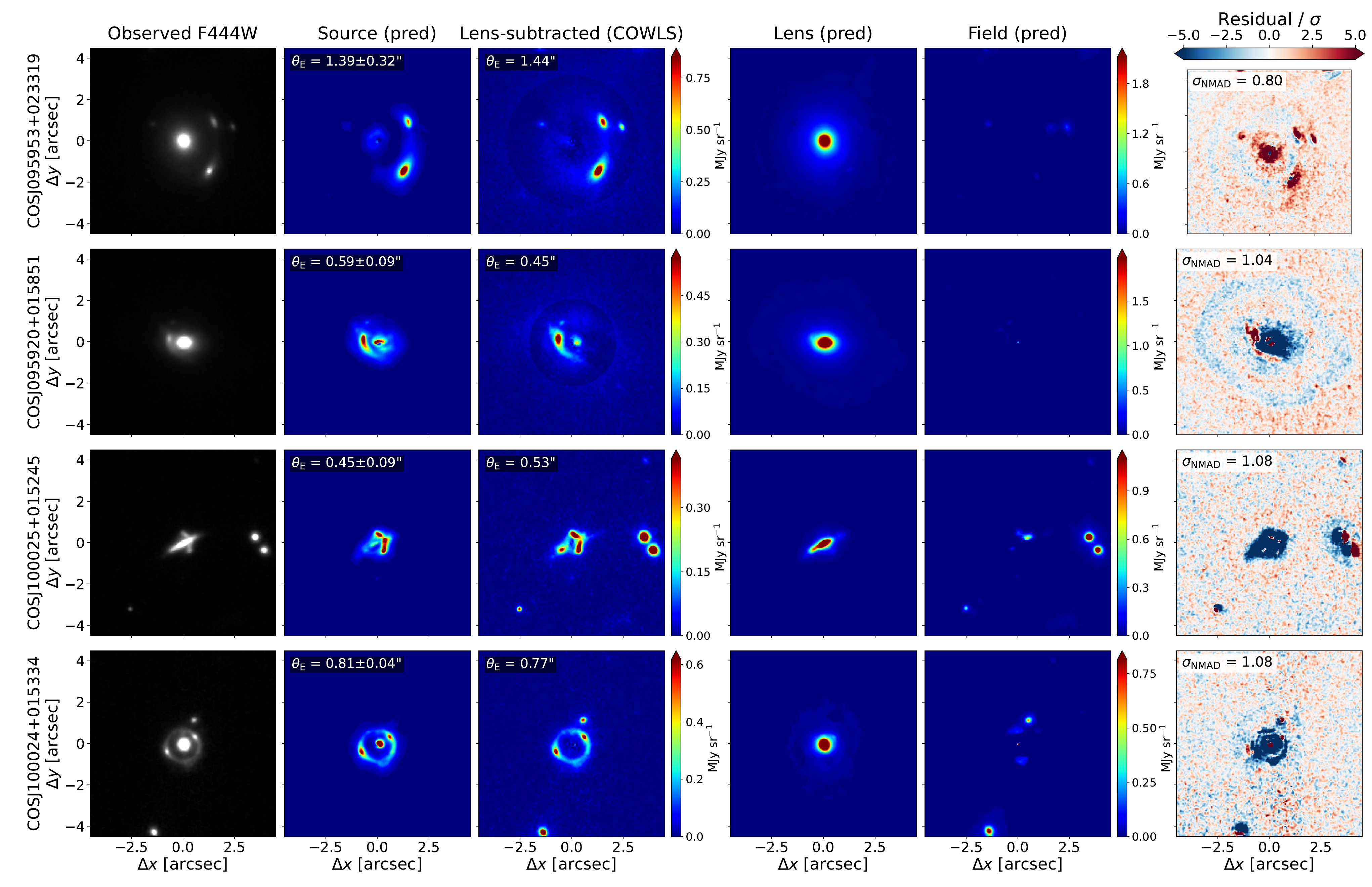}
    \caption{U-Net decomposition of four confirmed (M25) COWLS lenses in F444W. From left to right: observed
    image, predicted source, COWLS lens-subtracted image (observed image minus the lens-light model of
    \citealt{Nightingale2025}), predicted lens, predicted field, and the noise-normalised residual (observed
    image minus the three predicted components, divided by the noise). The source panels give the predicted
    Einstein radius ($\pm1\sigma$) and the COWLS catalogue value. Numbers in the residual panels show
    $\sigma_{\rm NMAD}$ of the residuals, where 1 corresponds to pure noise. Each panel is $9''\times9''$.}
    \label{fig:cowls_seg}
\end{figure*}

\subsection{Comparison with previous studies}
\label{sec:Discussion}

Earlier segmentation and decomposition studies differ in aims, data, and outputs, allowing only approximate comparisons. \citet{Ostdiek2022} labelled $98.7\%$ of main-lens pixels in simulated \textit{HST}-like images without neighbours, whereas our network assigns $87\%$ (lens), $94\%$ (source), and $90\%$ (field) with JWST noise and neighbours. GGSL-UNet \citep{Zhong2025} gave $0.35$\,mag source scatter on KiDS-like simulations ($\sim$1\,s/system), versus $0.14$\,mag in F150W and $8.5$\,ms/system (GPU) here. For Euclid DR1, AstroVink-TREX \citep{Vincken2026} uses a hybrid ViT--CNN on single-band $I_E$ cutouts to output three flux maps as preprocessing for mass modelling, reaching median Pearson correlations of $r=0.913$ (source) and $r=0.970$ (lens) against PyAutoLens fits (trained directly on PyAutoLens-derived targets), compared with our F444W correlation of $r=0.63$ ($r=0.73$ for M25) against COWLS lens-subtracted images. In expert validation of $\sim$3000 systems, segmentation caused modelling failures in $39$ cases ($1.3\%$ at $75\%$ consensus; $0.34$\,s/system on CPU).

Our main difference compared with previous works is that our U-Net works directly with multi-band JWST/NIRCam images and jointly predicts five lensing parameters together with their uncertainties. It also separates field galaxies as a third component, which is particularly important in deep JWST images. These galaxies contribute more than $10\%$ of the flux in the source region in $16$–$19\%$ of systems in F277W and F444W. Even when arcs overlap with field galaxies, our model recovers $94\%$ of the arc flux, compared with $98\%$ when there is no overlap.

\section{Conclusions}
\label{sec:Conclusion}
We have presented a U-Net that separates multi-band JWST/NIRCam images of strong gravitational lenses into
lens, lensed-source, and field components. In the same forward pass, the network predicts the Einstein radius,
the lens axis ratio, and the source position and axis ratio, together with their uncertainties. We trained the
network on PRISM simulations of single, binary, and group lenses in four COSMOS-Web filters (F115W, F150W,
F277W, and F444W), and then adapted it to real data using simulations placed on real COSMOS-Web backgrounds
and unlabelled, low-grade COWLS candidates.

On the simulated test set, the network assigns $87\%$ of the lens pixels, $94\%$ of the source pixels and
$90\%$ of the field pixels to the correct component, with an intersection over union of $0.83$ and $0.85$ for
the lens and the source. The Einstein radius is recovered with $\sigma_{\rm NMAD}=0.038''$ for all lenses and
$0.025''$ for single lenses, down to $0.15''$. The total fluxes of the three components are recovered with
biases below $4\%$, and the lens and source magnitudes with median offsets below $0.04$\,mag
and a scatter ($\sigma_{\rm NMAD}$) of $0.09$--$0.13$\,mag for the source and $0.14$--$0.21$\,mag for the lens in all four bands.


We applied the network to the $79$ COWLS lens candidates with grades M25 and S07--S12. The sum of the three predicted components reproduces the observed images well: the robust scatter of the normalised residuals is $1.03$--$1.07$, close to pure noise, and on average the components contain the full observed flux. The predicted Einstein radii agree with the catalogue values with $\sigma_{\rm NMAD}=0.199''$, a median ratio of $0.92$, and $r=0.66$ ($r=0.87$ for the $17$ confirmed lenses), while lens-light axis ratios match closely ($\sigma_{\rm NMAD}=0.097$, bias $-0.021$, $r=0.82$ for $70$ lenses). For F444W fluxes, lens recovery is tighter ($\sigma_{\rm NMAD}=0.086$, bias $-0.037$\,dex, $r=0.85$) than source recovery, which shows larger scatter and a positive bias ($\sigma_{\rm NMAD}=0.242$, bias $+0.092$\,dex, $r=0.71$). A quarter of the $\theta_{\rm E}$ predictions differ from the catalogue by more than a factor of $1.5$. By inspecting these outliers, we identified five causes: lenses with large Einstein radii or group-scale lenses, spiral or disc lenses, neighbouring galaxies close to the lens, very faint sources (all in the less certain S07 and S08 candidates), and compact lenses whose light overlaps so strongly with the source that the components are confused. The predicted uncertainty identifies many of these cases: for the $29$ lenses with a relative uncertainty below $20\%$, the scatter decreases to $0.119''$. The uncertainties are, however, underestimated on real data: the catalogue value lies within the predicted $1\sigma$ for $48\%$ of the lenses, and the uncertainties would have to be about $1.6$ times larger to be realistic.

Our results show that the network can be adapted to real images without lens models for the observed training data, but its accuracy depends on how well the simulations represent real lenses. During development, we found that the distribution of source positions relative to the lens centre and consistent labels for binary and group lenses were important to avoid biased Einstein radii. In our tests, adding simulated systems with large Einstein radii or enlarging the field of view did not improve the predictions for the COWLS lenses, most of which have $\theta_{\rm E}<1.5''$. Moreover, increasing the representation of large-Einstein-radius systems in the training set can make the decomposition of compact, small-$\theta_{\rm E}$ systems more challenging, highlighting a trade-off that remains to be investigated systematically. Large-Einstein-radius systems also remain the most challenging cases in our simulations (Appendix~\ref{app:limitations}), suggesting that more carefully designed, dedicated training sets may help improve the network's performance on these systems.

The network needs only $8.5$\,ms per system on a single GPU, several orders of magnitude faster than conventional lens modelling, which typically takes hours per system. This speed makes it useful as a first step for the large samples of strong lenses found by JWST and \textit{Euclid} \citep{Lines2026} and expected from \textit{Roman}. For \textit{Euclid} and \textit{Roman} images, the network would first need to be retrained or fine-tuned on simulations that match the PSFs, filters, pixel scales, and depths of these surveys. The predicted Einstein radius, lens axis ratio, and source position can serve as initial values or priors for detailed lens models, and the segmentation maps provide masks for the lens, the source, and nearby galaxies. The lens-subtracted source images allow the lensed galaxies to be studied directly, and the network can also help select the systems best suited for detailed modelling. Such modelling is needed for most science cases of strong lensing, for example measuring the mass distribution of lens galaxies or studying magnified high-redshift sources, and automated first steps can reduce the time needed per system.

The main limitations of the current method are the confusion between lens and source light where they overlap, the lower accuracy for group-scale lenses, spiral lenses, and lenses with close neighbours, which are rare in the training set, and the underestimated uncertainties. Future work will focus on larger and more diverse training sets, with more group-scale lenses with consistent labels, spiral and disc lenses, close neighbours, and systems with large Einstein radii in larger cutouts, and on calibrating the predicted uncertainties on real data. Longer training, new noise realisations in each epoch, and ensembles of networks may further improve the results. The method could also be adapted to \textit{Euclid} and \textit{Roman} images. This would require simulations with the point spread functions, pixel scales, filters, and noise properties of these surveys, while the network architecture and the training strategy could be adapted to the available bands.
\begin{acknowledgements}
The authors acknowledge support from the Research Council of Finland, the Jane and Aatos Erkko Foundation, the Finnish Ministry of Education and Culture (Global Programme), and the EuroHPC Plasma-AI project (RCF project number 373416). This work used the CANDIDE computer system at the IAP supported by grants from the PNCG, CNES and the DIM-ACAV and maintained by S. Rouberol. The authors wish to acknowledge CSC – IT Center for Science, Finland, for computational resources. We thank Natalie Hogg, James Nightingale, and the COWLS team. FA acknowledges the Organization of Libraries, Museums and Document Center of Astan Quds Razavi (Mashhad, Iran) for providing workspace and facilities.
\end{acknowledgements}
\vspace{-1.cm}
\bibliographystyle{bibtex/aa}
\bibliography{main}

\begin{appendix}

\section{Simulation data}
\label{app:sim}

\begin{figure*}
    \centering
    \includegraphics[width=\textwidth]{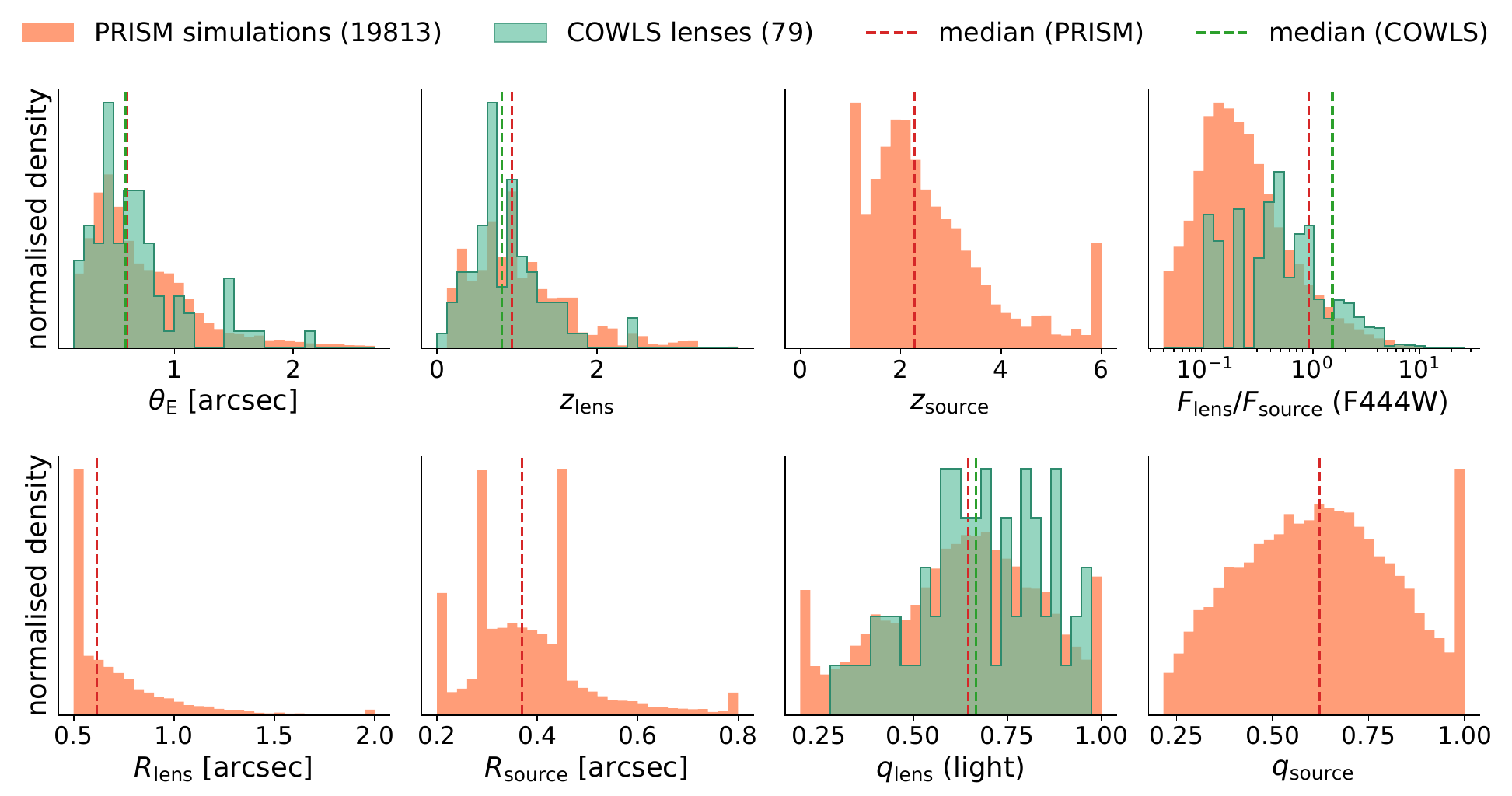}
    \caption{Distributions of the main parameters of the PRISM simulations (orange) and the COWLS test lenses (teal, where available). Dashed lines indicate the sample medians. All histograms are normalised to unit area.}
    \label{fig:sim_params_dist}
\end{figure*}

The distributions of the main parameters of the simulated lens systems are shown in Fig.~\ref{fig:sim_params_dist}, together with the available measurements for the COWLS test sample. The simulation sample consists of $19\,813$ systems, while the COWLS sample contains $79$ lenses. All histograms are normalised to unit area to facilitate comparison between the two samples.

The Einstein-radius distributions show good agreement, with median values of $0.602''$ and $0.585''$ for the simulations and COWLS lenses, respectively. The lens-redshift distributions also show broadly similar ranges, with median values of $0.935$ and $0.813$, respectively. The flux-ratio distributions, defined as the ratio of lens to lensed-source flux in the F444W band, have median values of $0.914$ and $1.519$ for the simulations and COWLS lenses, respectively. The lens-light axis-ratio distributions also show good agreement, with median values of $0.646$ and $0.667$, respectively. The figure additionally shows the distributions of the lens and source radii and axis ratios in the simulation sample.

\begin{figure*}
    \centering
    \includegraphics[width=1\textwidth]{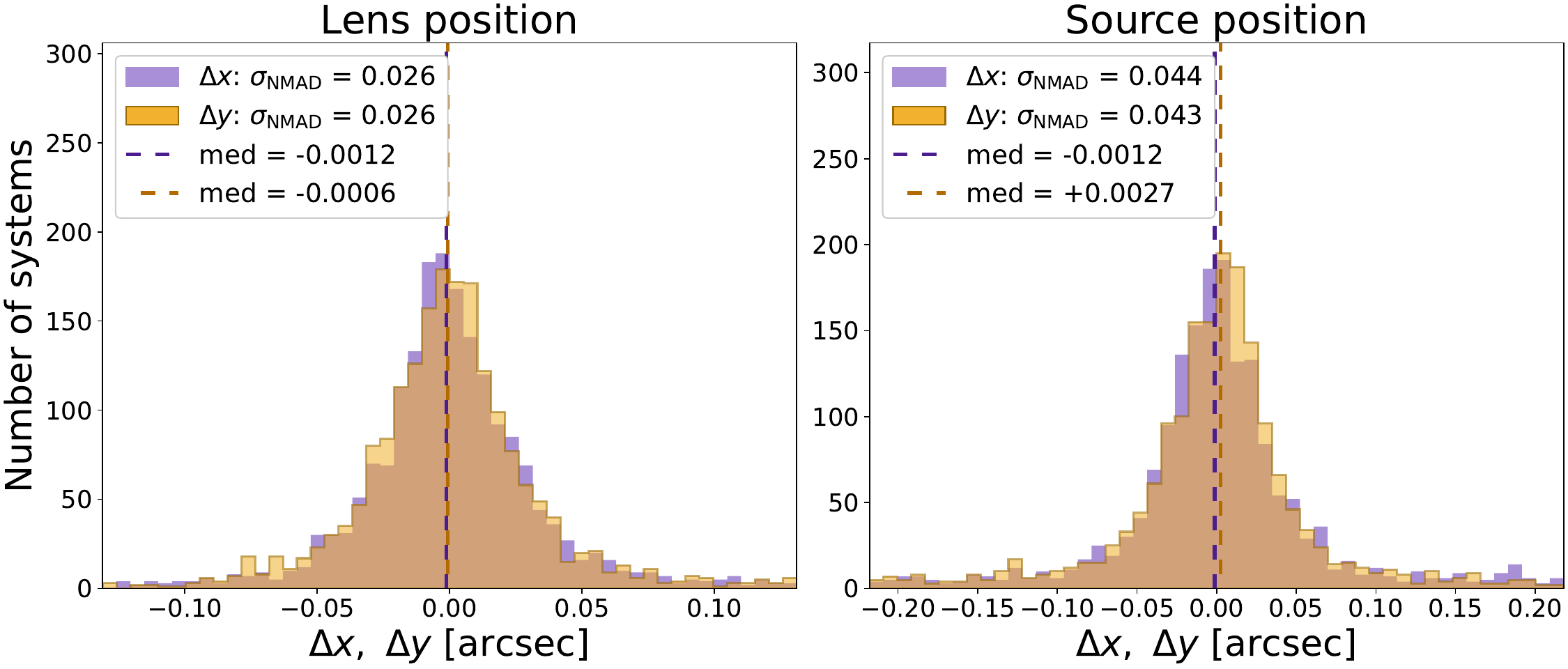}
    \caption{Position offsets ($\Delta = \mathrm{predicted} - \mathrm{true}$) for the lens centre (\textit{left}) and source position (\textit{right}) in the PRISM test set ($N=2018$). Histograms show $\Delta x$ (purple) and $\Delta y$ (gold), with dashed lines indicating the median offsets. The displayed range is $\pm 5\,\sigma_{\rm NMAD}$; systems outside this range are excluded from the plots but included in the statistics.}
    \label{fig:position_offsets}
\end{figure*}

Figure~\ref{fig:position_offsets} shows the distributions of the positional offsets for the lens centres and source positions in the simulated PRISM test set. The median offsets are close to zero for all four coordinates, indicating negligible systematic shifts. The lens centres are recovered with $\sigma_{\rm NMAD}=0.026''$ in both $x$ and $y$, while the source positions have slightly larger scatter, with $\sigma_{\rm NMAD}=0.044''$ in $x$ and $0.043''$ in $y$. The distributions are centred close to zero, although their standard deviations are larger than their $\sigma_{\rm NMAD}$ values, indicating the presence of tails in the offset distributions.

\section{Details of the method}
\label{app:method}

This appendix gives the details of the input data, data preparation, network architecture, and training that are summarised in Sect.~\ref{sec:method}.

\subsection{Data preparation}
\label{app:dataprep}
The half-width of the \(9''\) cutout (\(4.5''\)) is 1.5 times the largest Einstein radius in the simulations (\(3''\)) and approximately twice the largest Einstein radius in the COWLS sample (\(2.1''\)). For the median simulated system, only \(0.1\%\) of the lensed source light falls outside the cutout ($300 \times 300$ pixels), while only \(3\%\) of systems lose more than \(5\%\) of their source light. These systems mainly have Einstein radii larger than \(2''\).

We checked that the three components add up to the combined image: for the median system, the total flux of $L+S+F$ is $0.97$--$1.00$ times the total flux of $X$, depending on the band. The small difference comes from instrumental effects, such as the sky background, that PRISM adds only to the combined image.

To measure the noise level in each band, $\sigma_b$, we identify the empty sky pixels of the image. We mask all detected objects: pixels more than $3\sigma$ above the background in a copy of the image smoothed with a Gaussian of $2$ pixels (where $\sigma$ is the noise of the smoothed copy), grown by a border of 3 pixels, repeating the detection until the mask no longer changes. The smoothed copy is used only for this detection. We then compute $\sigma_b = 1.48\,\mathrm{MAD}$ of the remaining pixels of the original, unsmoothed image, where MAD is the median absolute deviation from the median. The factor $1.48 = 1/\Phi^{-1}(3/4)$ converts the MAD to the standard deviation for Gaussian noise \citep{hoaglin1983}, while the MAD itself is insensitive to remaining source pixels.

The parameters used in the input transformation were set empirically rather than by a formal optimisation. We checked them on $500$ systems drawn at random from all simulated systems, by changing one parameter at a time and measuring the effect on the network input, using the true source and noise images; this test does not involve the network. Most parameters have little effect: with our choices, only $0.006\%$ of the pixels reach the maximum value, and the noise term $4\sigma$ sets the softening for most systems. The threshold has the largest effect. With $1.5\sigma_b$, $96.5\%$ of the source pixels are kept and $7\%$ of pure-noise pixels remain, whereas $1\sigma_b$ keeps $17\%$ of the noise pixels and $3\sigma_b$ removes $20\%$ of the source pixels.

We also checked the choice of the central $80\times80$-pixel region used to calculate $s_{\rm in}$. This region is suitable for both data sets: the brightest point of the lens lies within one pixel ($0.03''$) of the centre for all COWLS lenses and 96\% of the simulated single-galaxy lenses. In some cutouts, a brighter object lies outside the box (18\% for COWLS and 21\% for the simulations), usually a neighbouring galaxy or group member; these objects do not affect $s_{\rm in}$, which is therefore mainly determined by the lens.

For the segmentation labels, the four bands of each component are summed and smoothed with a Gaussian of $\sigma = 1.5$ pixels, and a pixel is assigned to that component if the smoothed image exceeds three times its noise level. Because the simulated component images are noise-free, this noise level is measured on the noise realisation of the same system (the combined image minus the three components). The labels are multi-label: a pixel can belong to more than one component, for example where a lensed arc overlaps the lens or a field galaxy.

For the COWLS images, each lens and band is prepared separately. A centred $9''\times9''$ cutout is taken, converted to surface brightness, and resampled to the $300\times300$ grid with bilinear interpolation. Pixels outside the observed area are marked as invalid and filled with Gaussian noise of the measured noise level. No background is subtracted, as the COWLS images are already sky-subtracted (median sky level below $0.02\sigma_b$). The same linear normalisation and arcsinh input are then applied.

\subsection{Training the U-Net}
\label{app:unet}

Each level of an encoder branch consists of two $3\times3$ convolutions with group normalisation \citep{Wu2018} and leaky ReLU activation \citep{Maas2013}, followed by $2\times2$ max pooling. So that the input can be halved four times, the $300\times300$ pixel images are padded to $304\times304$ pixels by mirroring the four outermost pixel rows and columns at the right and bottom edges (no interpolation); the padded pixels are removed from the output. At every level, the features of the five branches are concatenated and combined by a $1\times1$ convolution. The bottleneck ($19\times19$ pixels, 512 channels) uses atrous spatial pyramid pooling \citep{Chen2018} with dilation rates of 1, 2, 4, and 8. The decoder restores the resolution with transposed convolutions and combines the result at every level with the fused encoder features through skip connections.

The decomposition head has 12 output channels (three components in four bands). The segmentation probability maps are obtained by applying a sigmoid function to the segmentation logits; each component has its own map.

Each physical parameter has its own small fully connected head. Its input combines the averaged bottleneck features, decoder features averaged over the regions that the segmentation assigns to the lens and to the source, and simple image moments (flux, size, centroid, and axis ratio) measured from the predicted lens and source images. Each parameter $y$ is standardised using the mean $\mu_y$ and standard deviation $\sigma_y$ of the training set,
\begin{equation}
    y_{\rm norm} = \frac{y-\mu_y}{\sigma_y}.
\end{equation}
For each parameter, the network predicts the standardised value $\hat{y}_{\rm norm}$ and a Laplace scale parameter $b_y$. The physical value is recovered as $\hat{y}=\mu_y+\sigma_y\hat{y}_{\rm norm}$, with a $1\sigma$ uncertainty of $\sqrt{2}\,\sigma_y b_y$.

The decomposition loss combines L1 losses for the lens, source, and field images, that is, the mean absolute difference between the predicted and true pixel values, with weights of 1, 3, and 1, respectively. The source loss receives an additional factor of two within the Einstein radius, where the lens light is brightest and the faint inner arcs and counter-images are most easily absorbed into the lens. Additional terms require the predicted components to reproduce the combined image, preserve the structure of the source arcs (an L1 loss on the image gradients), and recover the total fluxes of the individual components and of their sum. Where the lens and the source overlap, both components are additionally compared with their true images, with a weight of 3, so that the network recovers both rather than assigning the shared light to one of them. These weights were chosen by hand during development rather than by a systematic search: the lensed source is much fainter than the lens and covers fewer pixels, so with equal weights the loss would be dominated by the lens, and the higher weights for the source and the overlap regions prevent faint source light from being assigned to the lens.

The segmentation loss compares the predicted probabilities $P_k(p)$ with the labels $m_k(p)$ using a weighted binary cross-entropy,
\begin{equation}
\begin{split}
    L_{\rm seg} = -\frac{1}{3N_p}\sum_{k}\sum_{p}
    \Big[\, & w_k\,m_k(p)\ln P_k(p) \\
            & + \big(1-m_k(p)\big)\ln\big(1-P_k(p)\big) \Big],
\end{split}
\end{equation}
where $N_p$ is the number of pixels and $w_k=1,2,1$ for the lens, source, and field, respectively. The higher weight for the source compensates for its smaller number of pixels. Unlike $L_{\rm decomp}$, which can be dominated by the bright lens emission, $L_{\rm seg}$ treats all pixels equally regardless of their brightness, which helps the network identify faint source structures.

The parameter loss is based on the Laplace negative log-likelihood,
\begin{equation}
L_{\rm par} = \sum_y w_y \left( \frac{|\hat{y}_{\rm norm} - y_{\rm norm}|}{b_y} + \ln b_y \right),
\end{equation}
where $y$ runs over the predicted parameters and $w_y$ is the weight of each parameter: $1$ for $\theta_{\rm E}$ and the source axis ratio, and $0.5$ for the lens axis ratio and the source position (the lens axis ratio weight is raised to $3$ in the adaptation stage; Sect.~\ref{subsec:optimizing}). This loss optimises the parameter estimates and their uncertainties jointly. During the first five epochs, only the L1 term $|\hat{y}_{\rm norm} - y_{\rm norm}|$ is used, so that the estimates stabilise before the uncertainties are learned. Binary and group-scale lenses contain more than one lens galaxy, so a single lens axis ratio and source position relative to the lens do not describe them; for these systems, the loss terms of the lens axis ratio and the source position are set to zero.

The regularisation term, $L_{\rm reg}$, penalises lens or source light in regions assigned only to other components and field light in regions that contain only the source. It also encourages smooth lens emission and consistent source colours across bands, and relates the Einstein radius to the extent of the source segmentation. An auxiliary decomposition at one quarter of the image resolution provides additional supervision, with a weight of $0.3$.

We train the network with the AdamW optimiser \citep{Loshchilov2017}, using a learning rate of $2\times10^{-4}$, a weight decay of $10^{-5}$, a cosine learning-rate schedule, a batch size of $8$, and mixed-precision arithmetic. During training, each image is randomly flipped and shifted by up to six pixels; the source position and the lens centroid are transformed accordingly. Because large Einstein radii are rare in the simulations, training systems are drawn with a weight $\propto(\theta_{\rm E}/\tilde{\theta}_{\rm E})^{0.5}$, limited to the range $1/3$--$3$, where $\tilde{\theta}_{\rm E}$ is the median.

PRISM sets a lower limit of $\theta_{\rm E}=0.15''$, close to the PSF FWHM in F444W ($0.145''$), and assigns this value to systems with smaller Einstein radii. All $79$ COWLS test lenses have larger Einstein radii ($\theta_{\rm E}\geq0.17''$), so this limit does not affect the comparison. The 1.5\% of the training systems with exactly $\theta_{\rm E}=0.15''$ are down-weighted to the density of their neighbours. Systems with $\theta_{\rm E}>1''$ then make up 32\% of the training draws instead of 22\%. The validation loss used to select the epoch is defined as the sum of the image losses and the L1 error of the standardised parameters.

\subsection{Adaptation to observational data}
\label{app:adaptation}

We extracted $1737$ non-overlapping $9''\times9''$ image stamps in all four bands from an arbitrarily chosen tile of the COSMOS-Web DR1 NIRCam mosaics (tile A5, $0.03''$ per pixel), which provides more than enough stamps. Three of the $79$ COWLS test lenses lie near the edge of a stamp, where their light is labelled as field. We kept only stamps with full coverage in all bands, no detected source within $2''$ of the centre, and no bright star. With a probability of $0.6$, the full simulated image, including its simulated field galaxies and noise, is added to one of these stamps; the noise of the stamp and of the simulation then add in quadrature. The stamp is divided by the normalisation scale $s$ of a randomly chosen real COWLS lens (multiplied by a random factor between $0.7$ and $1.4$), so that the simulated lens, normalised to unity, has the same brightness relative to the real sky background as a real COWLS lens. To avoid placing a background galaxy on the lensed arcs, only stamps whose nearest real object lies beyond both $\theta_{\rm E}+0.8''$ and $0.3''$ outside the radius containing 98\% of the source light are used for a given system; if no stamp meets this condition, the system is used without a real background. The full stamp is added to the network input, while only its detected sources are added to the field target, together with the simulated field galaxies, so that the network is not trained to reproduce the sky noise. The stamps are randomly rotated and flipped, and $15\%$ of them are used only for validation.

In the PRISM simulations, the correlation between neighbouring pixels, measured on the noise images (the combined image minus the three components) of 500 random systems, is $0.31$ in F115W and F150W and $0.61$ in F277W and F444W. The stamps come from mosaics produced directly at $0.03''$ and give similar values ($0.31$ and $0.64$--$0.65$). The original COWLS images have $0.32$--$0.37$ in all four bands at their native pixel scale, but in F277W and F444W our resampling to $0.03''$ (Sect.~\ref{subsec:input}) raises this to $0.88$--$0.90$. To test whether this difference matters, we applied the same resampling to F277W and F444W of 500 simulated test systems, which raises their noise correlation from $0.61$ to $0.84$, and predicted them again with the trained network. The scatter of the Einstein radius changes from $\sigma_{\rm NMAD} = 0.034''$ to $0.037''$, the other parameters and the lens and source images are almost unchanged, and the median change of $\theta_{\rm E}$ per system is $0.005''$. The higher noise correlation of the resampled COWLS images therefore has only a small effect on the results.

For images that are not placed on a real background, with a probability of $0.5$, we use the noise level of a randomly chosen low-grade COWLS image (one of the 224 candidates with grades S00--S06, which are not in the test set), multiplied by a random factor between $0.7$ and $1.5$; Gaussian noise is added in each band where the simulation is less noisy than this level. For F277W and F444W, which were observed with $0.06''$ pixels and resampled to $0.03''$, the added noise is correlated between neighbouring pixels in the same way. The arcsinh input is then recomputed with the new noise level; the target images are unchanged.

Real lenses are often accompanied by nearby galaxies, while the clear region described above removes real galaxies close to the simulated lens. Without this augmentation, the network therefore assigned nearby galaxies to the lens. We add two types of neighbours, both labelled as field: (i) for single-galaxy lenses, with a probability of $0.5$, one or two companion galaxies, taken as the lens light of another simulated system, made $0$--$3$ mag fainter than the lens and placed $0.5''$--$3.5''$ from the centre; and (ii) with a probability of $0.5$ for images on a real background, one or two real galaxies cut out of other COSMOS-Web stamps and placed $0.5''$--$2.5''$ from the centre. Neighbours are never placed on the lensed arcs, and elongated neighbours are not placed in a tangential orientation, so that they cannot be confused with arcs. No companions are added to binary and group lenses, whose neighbouring galaxies are part of the lens.

Some observed arcs are redder and fainter than the simulated sources. With a probability of $0.4$, the colour of the source is changed by $-0.5$ to $+2.5$ mag in F115W$-$F444W, and with a probability of $0.3$ the source is made fainter by a factor of up to four. For systems with $\theta_{\rm E}>1.2''$, with a probability of $0.5$ the source is instead made both strongly redder ($1.5$--$3$ mag) and fainter (by a factor of $0.2$--$0.6$). The combined image changes by the same amount, so the labels remain exact.

At each training step, a batch of four real images is processed in addition to the simulated batch, and we require that the predicted components reproduce the observed image,
\begin{equation}
    L_{\rm real} = \big\langle |\hat{L}+\hat{S}+\hat{F}-X_{\rm norm}| \big\rangle
    + 0.5\,\Big|\ln\frac{\sum(\hat{L}+\hat{S}+\hat{F})}{\sum X_{\rm norm}}\Big|_{r<3''},
\end{equation}
added to the total loss with a weight of $0.5$. The simulations continue to determine how the light is divided between the components, while the observed images constrain the total amount and distribution of the light.

In this stage, the overlap term of $L_{\rm decomp}$ is extended to the source--field and lens--field overlaps (also with a weight of 3), so that the lensed arcs are not absorbed by superposed field galaxies. In addition, the weight $w_y$ of the lens axis ratio in $L_{\rm par}$ is raised from 0.5 to 3.

\section{Limitations on observed lenses}
\label{app:limitations}
\begin{figure}
    \includegraphics[width=1\columnwidth]{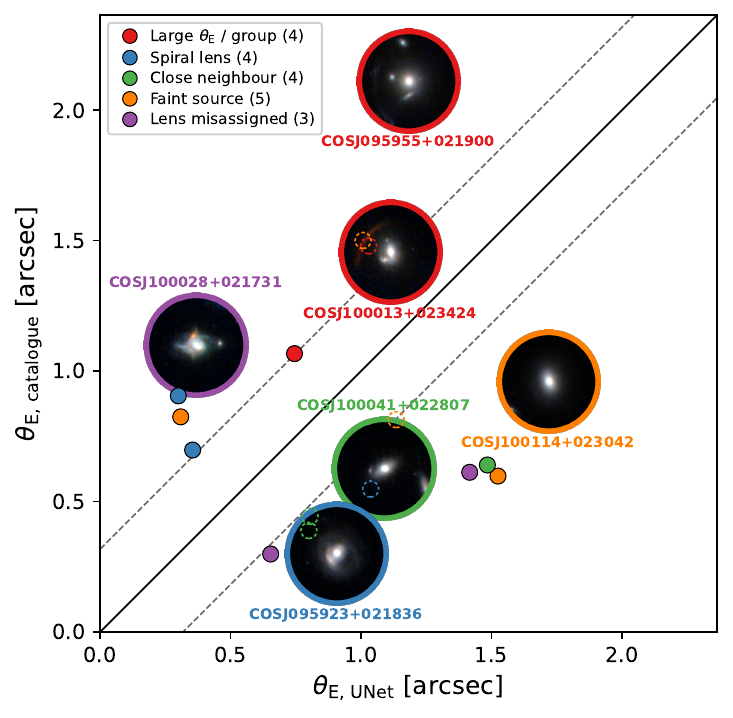}
    \caption{Predicted versus catalogue Einstein radii of the $20$ COWLS lenses whose prediction differs from the
    catalogue value by more than $1\sigma$ (dashed lines). Colours give the cause found by visual inspection (lens
    misassigned: the lens light is assigned to the source or the field). Six lenses are shown as RGB images.}
    \label{fig:cowls_outlier}
\end{figure}

To understand the larger discrepancy between our predicted Einstein radii and those measured by \citet{Nightingale2025} for the observed lenses, we inspected by eye, in all four bands, the $20$ outliers, defined as lenses whose predicted Einstein radius differs from the catalogue value by more than one standard deviation of the differences ($|\Delta\theta_{\rm E}| > 0.32''$). The catalogue values are themselves measurements from lens models, with their own uncertainties and possible systematic errors, so part of the difference may come from the catalogue rather than from the network, and some of these lenses agree with the catalogue within the combined uncertainties. We assigned each lens to one group, according to the main cause of the error: (i) group lenses or lenses with large Einstein radii, where more than one lens galaxy is present or the arcs reach the edge of the image; (ii) spiral or disc lenses, where spiral arms or star-forming clumps of the lens are visible; (iii) close neighbours, where a galaxy near the lens or the arcs is assigned to the source or the lens; (iv) faint sources, where the arcs are barely visible above the noise; and (v) misassigned lenses, where the lens light is assigned to the source or the field. The five groups are shown in Fig.~\ref{fig:cowls_outlier} and described below.

(i) Large Einstein radii and group lenses (four lenses). Here the Einstein radius is underestimated even when the arc is segmented well, as in COSJ100013+023424; in the compact group COSJ095955+021900 the outer images are assigned to the field. Group-scale systems make up only $\sim\!3$--$4\%$ of the simulations, and their arcs often reach the edge of the $9''$ image.

(ii) Spiral and disc lenses (four lenses), whose spiral arms or star-forming clumps are partly interpreted as arcs (e.g.\ COSJ095923+021836). Such lenses are rare in our simulations, in which the lens light is described by a single Sérsic profile.

(iii) Close neighbours (four lenses), which are assigned to the source or the lens and make the Einstein radius too large (e.g.\ COSJ100157+021407). Neighbours this close to the lens are also rare in our simulations.

(iv) Very faint sources (five lenses, all S07 or S08 candidates), where the network puts mainly the lens core into the source; these lenses all have large predicted uncertainties ($\sigma_{\theta_{\rm E}}/\theta_{\rm E}>0.3$).

(v) Misassigned lenses (three lenses), where lens and source light overlap so strongly that the compact lens is assigned to the source or the field.

A wrong decomposition does not always lead to a wrong Einstein radius: in the confirmed lens COSJ100119+014849, the Einstein radius agrees with the catalogue ($0.99\pm0.30''$ against $1.14''$), but a bright edge-on neighbour is assigned to the source. Because most problematic cases have large predicted uncertainties, the uncertainty is useful to select reliable results, but its absolute value should be scaled up by about $1.6$ on real data.

The assignment of lens light to the source, seen most clearly in groups (iv) and (v), also affects the source photometry beyond the outliers. Within $\theta_{\rm E}+1''$, the predicted source and field contain a median of $1.4$ times the flux of the COWLS lens-subtracted image (Sect.~\ref{subsec:results_cowls}), whereas the source flux is recovered to within a few per cent on the simulations. This excess is concentrated at the lens centre, while the arcs themselves agree well in position and shape. Source fluxes and colours measured from the predicted images of observed lenses should therefore exclude the central region or be checked against a lens-light model.

When the source is bright and compact, the network separates it well, even close to the lens and for small Einstein radii. The results could be improved by adding more group-scale lenses, spiral and disc lenses, close neighbours, and dark-matter substructure to the simulations, by using larger cutouts for systems with large Einstein radii, and by calibrating the uncertainties on observed lenses.

\onecolumn

\section{Decomposition of all COWLS lenses}
\label{app:cowls_all}
\begin{figure*}[ht!]
    \centering
    \includegraphics[width=\textwidth]{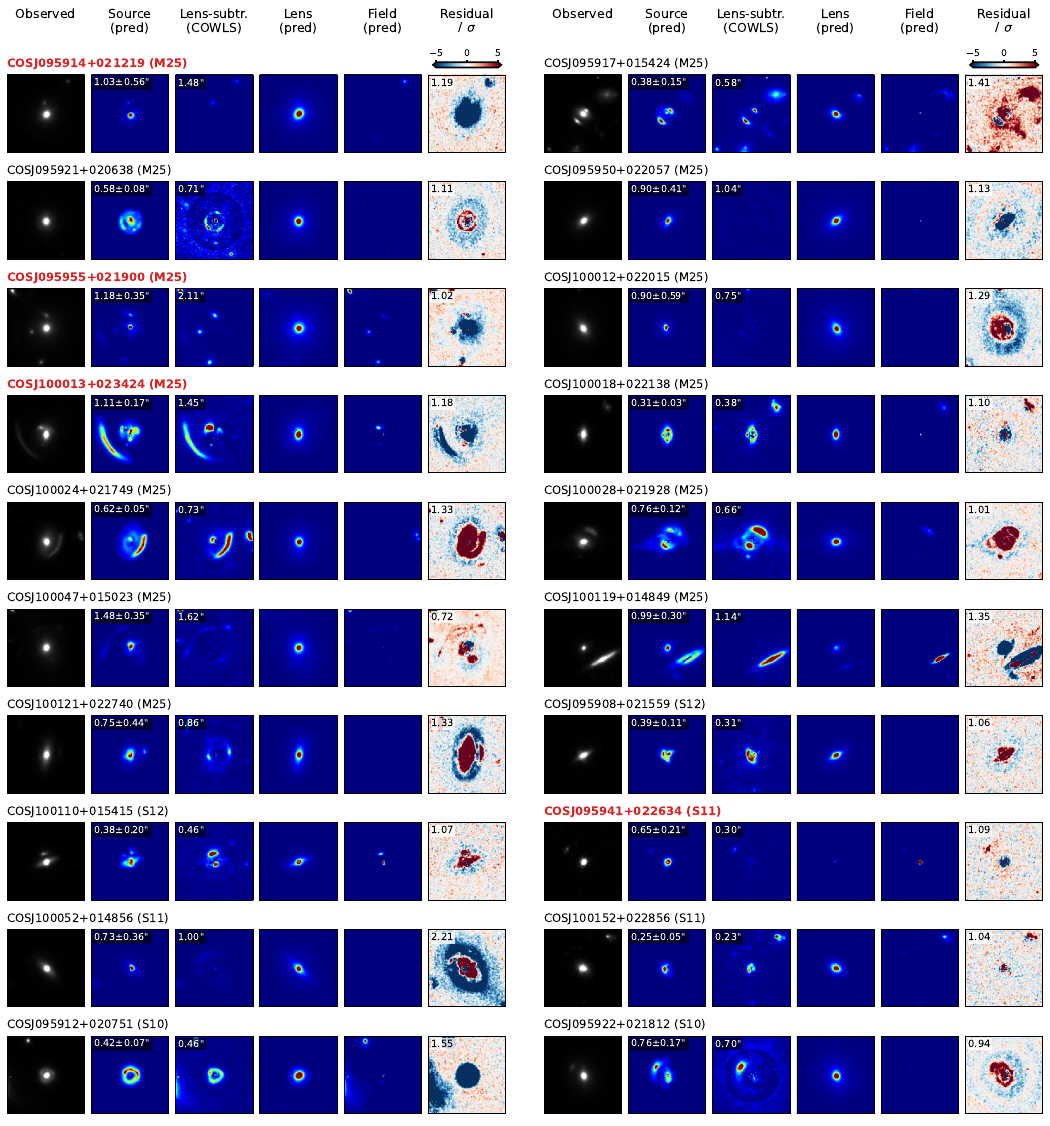}
    \caption{U-Net decomposition of the COWLS lenses in F444W, ordered by grade. For each lens, from left to right: observed image, predicted
    source, COWLS lens-subtracted image, predicted lens, predicted field, and the residual divided by the noise (See Figure \ref{fig:cowls_seg} for more details).}
    \label{fig:app_cowls1}
\end{figure*}

\begin{figure*}[ht!]
    \centering
    \includegraphics[width=\textwidth]{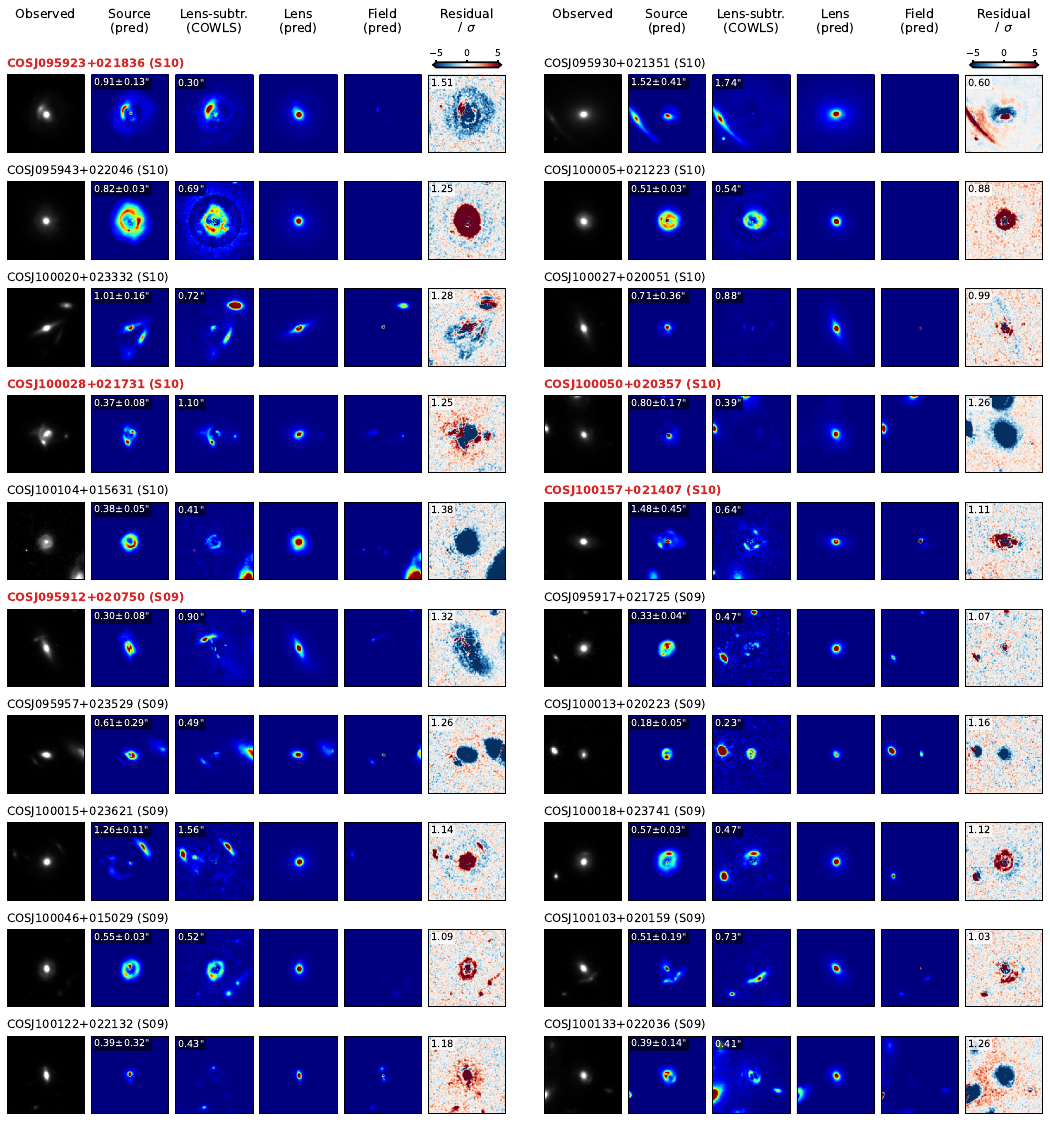}
    \caption{As Fig.~\ref{fig:app_cowls1}, for lenses 21--40.}
    \label{fig:app_cowls2}
\end{figure*}

\begin{figure*}[ht!]
    \centering
    \includegraphics[width=\textwidth]{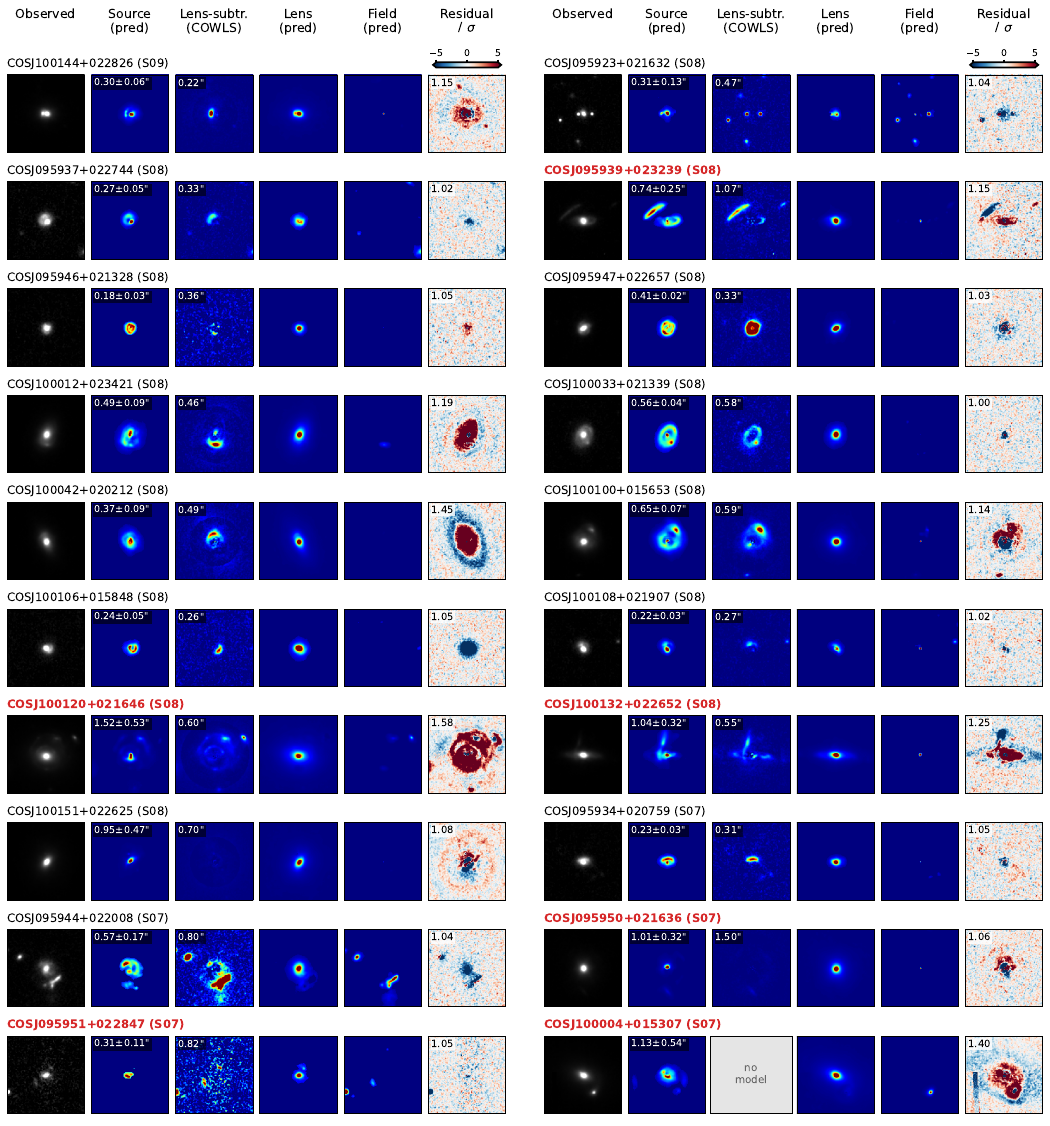}
    \caption{As Fig.~\ref{fig:app_cowls1}, for lenses 41--60.}
    \label{fig:app_cowls3}
\end{figure*}

\begin{figure*}[ht!]
    \centering
    \includegraphics[width=\textwidth]{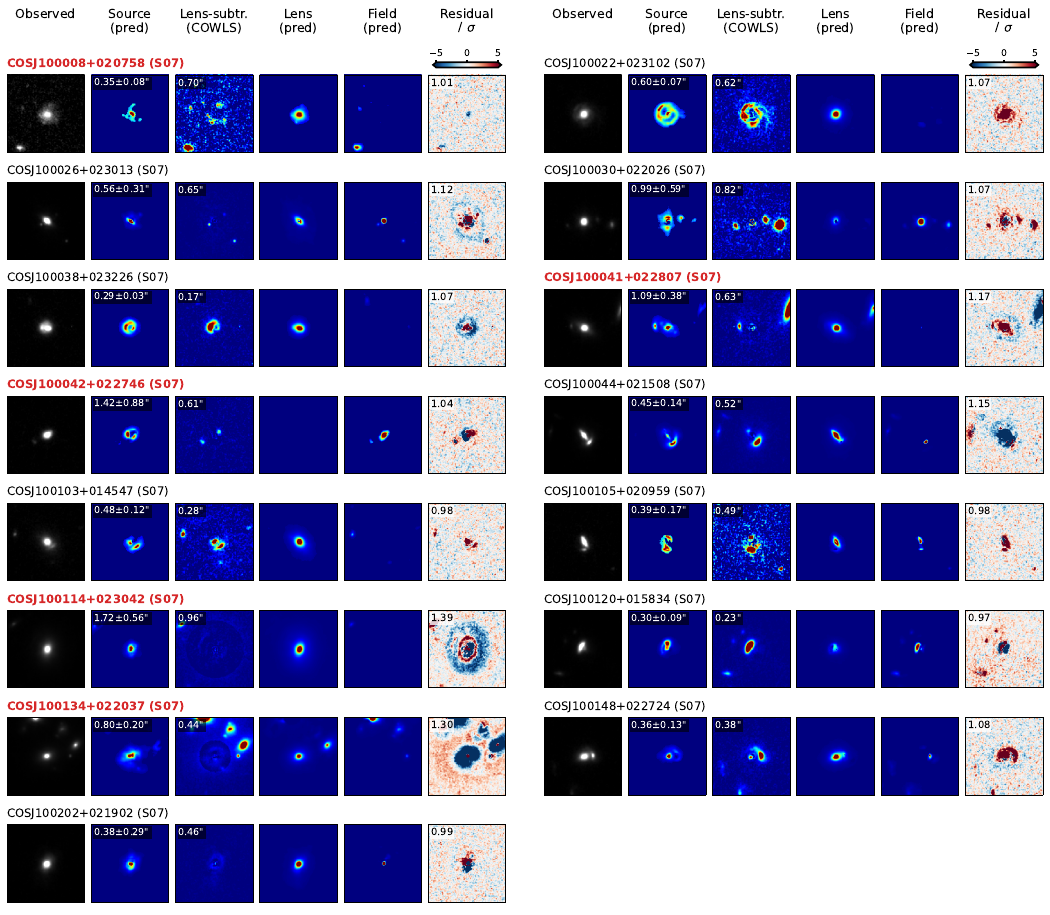}
    \caption{As Fig.~\ref{fig:app_cowls1}, for lenses 61--75.}
    \label{fig:app_cowls4}
\end{figure*}

Figures~\ref{fig:app_cowls1}--\ref{fig:app_cowls4} show the F444W decomposition of the other $75$ COWLS lenses in
the same layout as Fig.~\ref{fig:cowls_seg}, ordered by grade. The decomposition in all four bands and in RGB is
available on Zenodo. Names in red indicate the 20 outlier systems defined in Appendix~\ref{app:limitations}.

\FloatBarrier







\FloatBarrier 
\twocolumn
\onecolumn

\FloatBarrier 
\clearpage

\end{appendix}
\end{document}